\documentclass[aps,pra,twocolumn,superscriptaddress, notitlepage,10pts, showkeys]{revtex4-1}

\usepackage{graphicx}
\usepackage{gensymb}
\usepackage{amsmath,siunitx}
\usepackage{subfig}
\usepackage{braket}
\usepackage{booktabs}
\usepackage[dvipsnames]{xcolor}
\definecolor{myblue}{named}{MidnightBlue}
\usepackage{xr-hyper}
\usepackage[colorlinks=true,citecolor=myblue,linkcolor=myblue,urlcolor=myblue]{hyperref}
\usepackage{amssymb,amsthm}
\usepackage{enumitem}
\usepackage{microtype}
\usepackage{mathtools}
\usepackage{caption}
\usepackage{tikz}
\usepackage{rotating}
\usepackage{url}
\usepackage{orcidlink}
\usepackage{multirow, bm} 

\makeatletter
\def\thickhline{%
  \noalign{\ifnum0=`}\fi\hrule \@height \thickarrayrulewidth \futurelet
   \reserved@a\@xthickhline}
\def\@xthickhline{\ifx\reserved@a\thickhline
               \vskip\doublerulesep
               \vskip-\thickarrayrulewidth
             \fi
      \ifnum0=`{\fi}}
\makeatother

\newcommand{\rzero}{r_0}
\newcommand{\sphi}{\sigma^2_\varphi}
\newcommand{\E}{\mathbb{E}}

\newcommand{\etasmf}{\eta_{\mathrm{SMF}}}

\newcommand{\etastat}{\eta_{\mathrm{static}}}
\newcommand{\etadet}{\eta_{\mathrm{det}}}
\newcommand{\Htwo}{H_2}
\newcommand{\nr}{n_{\mathrm{radial}}}
\newcommand{\fAO}{f_{\mathrm{AO}}}
\newcommand{\fG}{f_{\mathrm{G}}}
\newcommand{\Rrep}{R_{\mathrm{rep}}}
\newcommand{\Dsys}{D_{\mathrm{sys}}}

\begin{document}

\title{\Large\textbf{Where to Place and When to Operate an Optical Ground Station: a Machine Learning Based Approach}}

\author{Gianluca De Santis \orcidlink{0009-0005-2393-6076}}
\email{gianluca.desantis@tii.ae}
\affiliation{Quantum Research Center, Technology Innovation Institute, PO Box 9639 Abu Dhabi, United Arab Emirates}
\affiliation{Sorbonne Université, CNRS, LIP6, 4 Place Jussieu, Paris F-75005, France}

\author{Hannah Thiel \orcidlink{0000-0002-1093-6780}}
\affiliation{Vigo Quantum Communication Center, University of Vigo, Vigo E-36310, Spain}
\affiliation{Escuela de Ingeniería de Telecomunicación, Department of Signal Theory and Communications, University of Vigo, Vigo E-36310, Spain}
\affiliation{AtlanTTic Research Center, University of Vigo, Vigo E-36310, Spain}

\author{Lukas Tiefenthaler \orcidlink{0000-0002-0390-0931}}
\affiliation{Vigo Quantum Communication Center, University of Vigo, Vigo E-36310, Spain}
\affiliation{Escuela de Ingeniería de Telecomunicación, Department of Signal Theory and Communications, University of Vigo, Vigo E-36310, Spain}
\affiliation{AtlanTTic Research Center, University of Vigo, Vigo E-36310, Spain}

\author{\mbox{Matthias Gritzner\,\orcidlink{0009-0008-1787-5547}}}
\affiliation{Institut für Experimentalphysik, Universität Innsbruck, Technikerstr. 25, 6020 Innsbruck, Austria}

\author{\mbox{Kimia Mohammadi \orcidlink{0009-0002-4688-3761}}}
\affiliation{Institute for Quantum Computing, Department of Physics and Astronomy, University of Waterloo, 200 University Ave W, Waterloo, N2L 3G1, Ontario, Canada}

\author{Paul J. Godin \orcidlink{0000-0002-5587-8422}}
\affiliation{Institute for Quantum Computing, Department of Physics and Astronomy, University of Waterloo, 200 University Ave W, Waterloo, N2L 3G1, Ontario, Canada}

\author{Agustin Sanchez}
\affiliation{Quantum Research Center, Technology Innovation Institute, PO Box 9639 Abu Dhabi, United Arab Emirates}

\author{Konstantin Kravtsov \orcidlink{0000-0003-4499-4089}}
\affiliation{Quantum Research Center, Technology Innovation Institute, PO Box 9639 Abu Dhabi, United Arab Emirates}

\author{\mbox{Sana Amairi-Pyka \orcidlink{0000-0001-9502-4176}}}
\affiliation{Quantum Research Center, Technology Innovation Institute, PO Box 9639 Abu Dhabi, United Arab Emirates}

\author{Thomas Jennewein \orcidlink{0000-0003-3545-7505}}
\affiliation{Institute for Quantum Computing, Department of Physics and Astronomy, University of Waterloo, 200 University Ave W, Waterloo, N2L 3G1, Ontario, Canada}
\affiliation{Department of Physics, Simon Fraser University, Burnaby, Canada}

\author{Eleni Diamanti \orcidlink{0000-0003-1795-5711}}
\affiliation{Sorbonne Université, CNRS, LIP6, 4 Place Jussieu, Paris F-75005, France}

\author{James A. Grieve \orcidlink{0000-0002-2800-8317}}
\affiliation{Quantum Research Center, Technology Innovation Institute, PO Box 9639 Abu Dhabi, United Arab Emirates}

\author{Jasminder S. Sidhu \orcidlink{0000-0002-6167-8224}}
\affiliation{School of Mathematical and Physical Sciences, University of Sheffield, Sheffield, S3 7RH, UK}
\affiliation{Dahlem Center for Complex Quantum Systems, Freie Universität Berlin, 14195 Berlin, Germany}

\begin{abstract}

Atmospheric turbulence is a major obstacle to high-performance and reliable free-space optical links for satellite communications. Its spatial and temporal variability presents two distinct challenges for optical ground station (OGS) deployment and operational scheduling: identifying favourable sites for new stations and selecting which station is prioritised when multiple OGSs share simultaneous satellite visibility. We develop two machine-learning approaches, exploiting ground-level observations, that address both challenges by estimating and forecasting the atmospheric Fried parameter, $r_0$. For site assessment, a XGBoost classifier estimates the distribution of turbulence regimes at different candidate locations, achieving cross-site overlap scores of $79-92\%$ between predicted and observed turbulence distributions. For operational scheduling, our intra-night forecasting framework predicts turbulence evolution from an initial two hours of observation, combining a Long Short-Term Memory network for quantitative forecasting with a Random Forest classifier to predict whether turbulence conditions will improve, remain stable, or deteriorate. We use a simplified analytical model of adaptive-optics-assisted decoy-state downlink BB84 to establish a relationship between $r_0$ and pass-averaged secure key rate, connecting atmospheric conditions to quantum communication performance. Together, these results demonstrate the potential of meteorology-driven machine learning to inform OGS deployment and scheduling, providing a timely data-driven decision for future quantum networking applications.

\end{abstract}

\maketitle

\section{Introduction}
\label{sec:introduction}

\noindent
Satellite optical communications are an essential component of global communication infrastructures. In the classical domain, optical satellite links enable the high-capacity transmission of Earth observation data and broadband communications over intercontinental distances~\cite{kaushal2016optical,kodheli2020satellite}. In the quantum domain, satellites provide a practical means of distributing quantum states over global scales, overcoming the few-hundred-kilometre distance limit imposed by attenuation in optical fibres and the no cloning theorem~\cite{Wootters1982,Huebel2007}. Recent demonstrations of satellite \emph{quantum key distribution} (QKD) and entanglement distribution have therefore established free-space optical links as a key technology for future quantum communication networks~\cite{bedington2017progress, sidhu2021advances}. 
Both classical and quantum satellite links rely on \emph{optical ground stations} (OGSs) as the interface between space and terrestrial networks. Their performance is heavily influenced by atmospheric turbulence, whose optical distortion can be quantified by the atmospheric coherence length, known as the Fried parameter $r_0$~\cite{fried1966optical}. Fluctuations of the atmospheric refractive index distort the optical wavefront, producing beam wander, scintillation, and phase aberrations that reduce coupling efficiency and communication performance. \emph{Adaptive optics} (AO) mitigates these effects by compensating wavefront distortions and can substantially improve single-mode fibre coupling and, consequently, the performance of free-space optical and quantum links~\cite{hardy1998adaptive,tyson2022principles,pugh2020adaptive,gruneisen2021adaptive,marulanda2024analysis, mohammadi2026viability}. Since turbulence varies both geographically and temporally, its characterization is therefore relevant to two complementary problems: selecting suitable OGS locations and determining when existing stations should be operated. Recent analyses further suggest that the practical value of optical satellite links is increasingly determined by weather-driven service availability and utilization rather than peak optical capacity~\cite{turyshev2026optical}.
Atmospheric optical turbulence has traditionally been predicted using physics-based approaches that combine numerical weather prediction with turbulence parameterizations~\cite{masciadri2017optical,Osborn2018,Osborn2023,Quatresooz2023}. Although these methods provide a physically grounded means of forecasting, their accuracy is constrained by the spatial and temporal resolution of the underlying atmospheric models and, in some implementations, by the availability of vertically resolved observations from specialized instrumentation~\cite{trinquet2007statistical,qian2021modelling,Quatresooz2023}. This motivates complementary data-driven approaches that infer turbulence directly from routinely available meteorological measurements.

%--

\subsubsection{Related Work}

\noindent
\emph{Machine learning} (ML) has emerged as a promising approach for this task, with studies demonstrating turbulence estimation and forecasting using tree-based methods, boosting algorithms, convolutional and recurrent neural networks, and physics-informed models~\cite{Wang2014,Wang2016,jellen2020machine,jellen2021machine,islam2025free,saha2022turbulence,Jaouni2025,jellen2023hybrid,pierzyna2023pi,yin2025tmts,vorontsov2020atmospheric}. Applications have expanded from astronomical observatories to maritime, metropolitan, and urban environments~\cite{Lionis2022,Lionis2023,Grose2023,Celik2024,Jaouni2025,cherubini2022forecasting,pierzyna2023pi,medlej2026short,basu2026leveraging}, while recent work has explored the reconstruction of long-term turbulence climatologies from limited measurement campaigns and the transfer of models between geographically distinct locations~\cite{pierzyna2025otclim}. These developments indicate the potential of ML to reduce the dependence on specialized instrumentation and to extend turbulence prediction beyond individual measurement sites. 
Several limitations, however, remain relevant to the deployment of ML for optical communication networks. Many studies rely on datasets of limited duration, and meteorological and optical measurements are sometimes collected at different locations. These limitations may reduce the transferability of the learned relationships~\cite{Wang2016,Lionis2022,cherubini2022forecasting,pierzyna2025otclim,medlej2026short,Jaouni2025,Grose2023}. More importantly, most models are trained and evaluated at the same geographical location, and systematic assessment of cross-site generalization remains limited. Existing demonstrations include transfer between two urban sites~\cite{saha2022turbulence}, comparisons between an astronomical observatory and an urban location~\cite{jellen2024effective}, and geographically broader analyses across New York State~\cite{pierzyna2025otclim}. For OGS deployment, however, the pertinent question is not predicting turbulence at established measurement sites, but reliably extrapolating from existing observations to candidate locations where long-term turbulence measurements are unavailable. Furthermore, existing studies predominantly predict turbulence itself, whereas network operation ultimately depends on communication-level quantities that determine link quality and availability.
A summary of ML works on turbulence forecasting is reported in Tab.~\ref{tab:sota}.

%--

\subsubsection{Scope and Contribution}
\noindent
Here, we address these open challenges by developing a data-driven framework that links routinely available ground-level meteorological observations to the performance of free-space quantum key distribution links.
We consider two complementary prediction tasks. First, we investigate cross-site turbulence classification to assess whether models trained at existing OGS locations can generalize to geographically distinct sites, providing a basis for data-driven OGS site assessment. Second, we develop an intra-night forecasting approach that uses measurements acquired shortly after sunset to predict the subsequent evolution of atmospheric turbulence, enabling the prospective selection and scheduling of OGSs beyond data acquisition. Finally, we connect the predicted turbulence to AO-assisted optical performance through the Fried parameter, establishing a pathway from local meteorological observations to communication-level metrics relevant to satellite QKD. Unlike much of the existing literature, our measurements were collected at OGSs located near developed urban centres rather than at remote or high-altitude astronomical sites. This setting is directly relevant to future quantum communication networks, where OGSs are expected to operate in proximity to terrestrial users and infrastructure and may therefore experience atmospheric conditions distinct from those typically represented in existing turbulence datasets.

\section{Methods}
\label{sec:methods}

\noindent
This section presents the data-driven framework for turbulence-based OGS site assessment and intra-night forecasting. We first motivate the approach, then describe the two prediction tasks, their datasets, models, and evaluation procedures, and report the corresponding results.

\noindent

\begin{figure*}[htbp]
\centering

% Row 1
\subfloat[][\emph{}]
{\includegraphics[width=.35\textwidth]{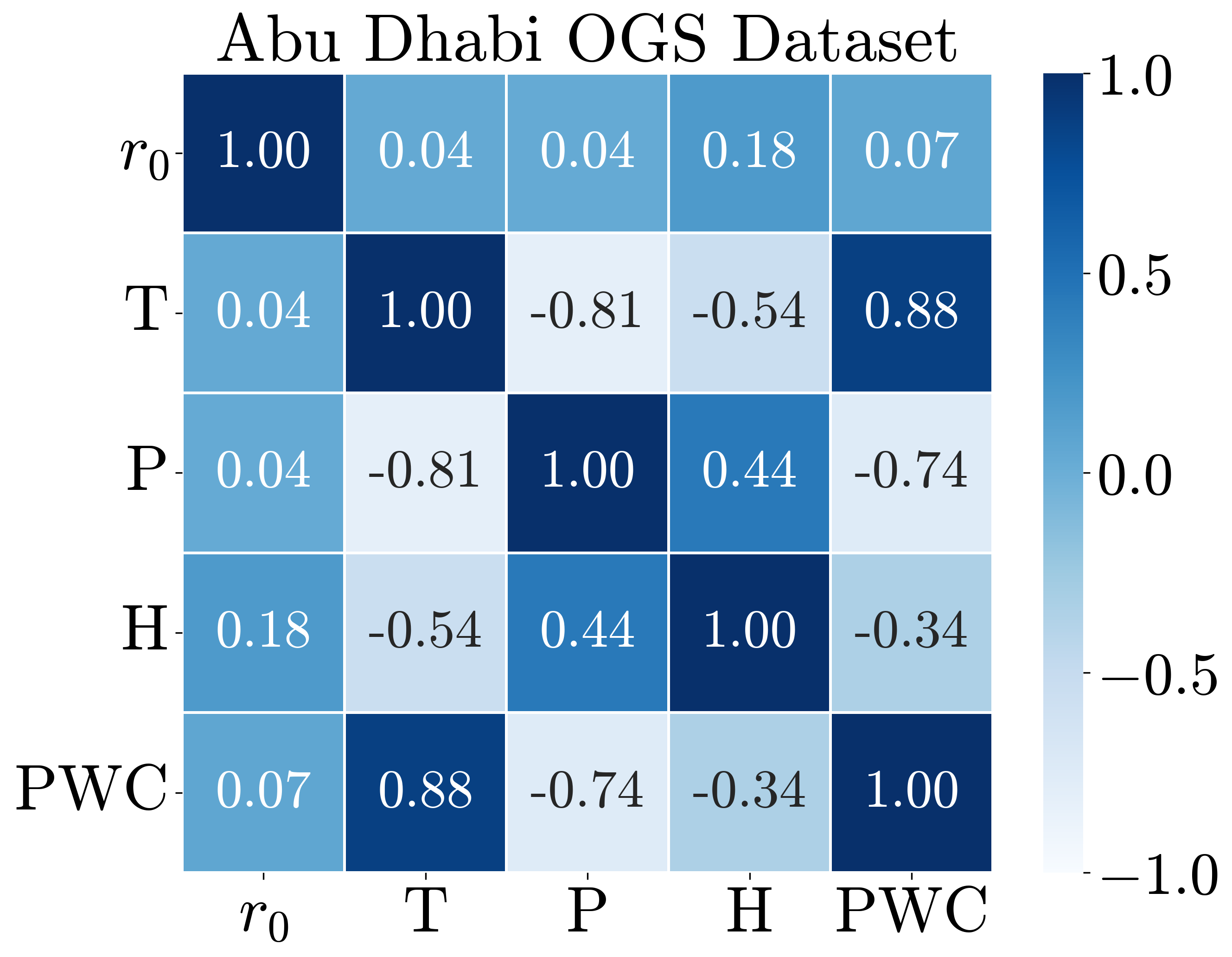}
\label{fig:corr_matrix_abu}}
% \hfill
\subfloat[][\emph{}]
{\includegraphics[width=.35\textwidth]{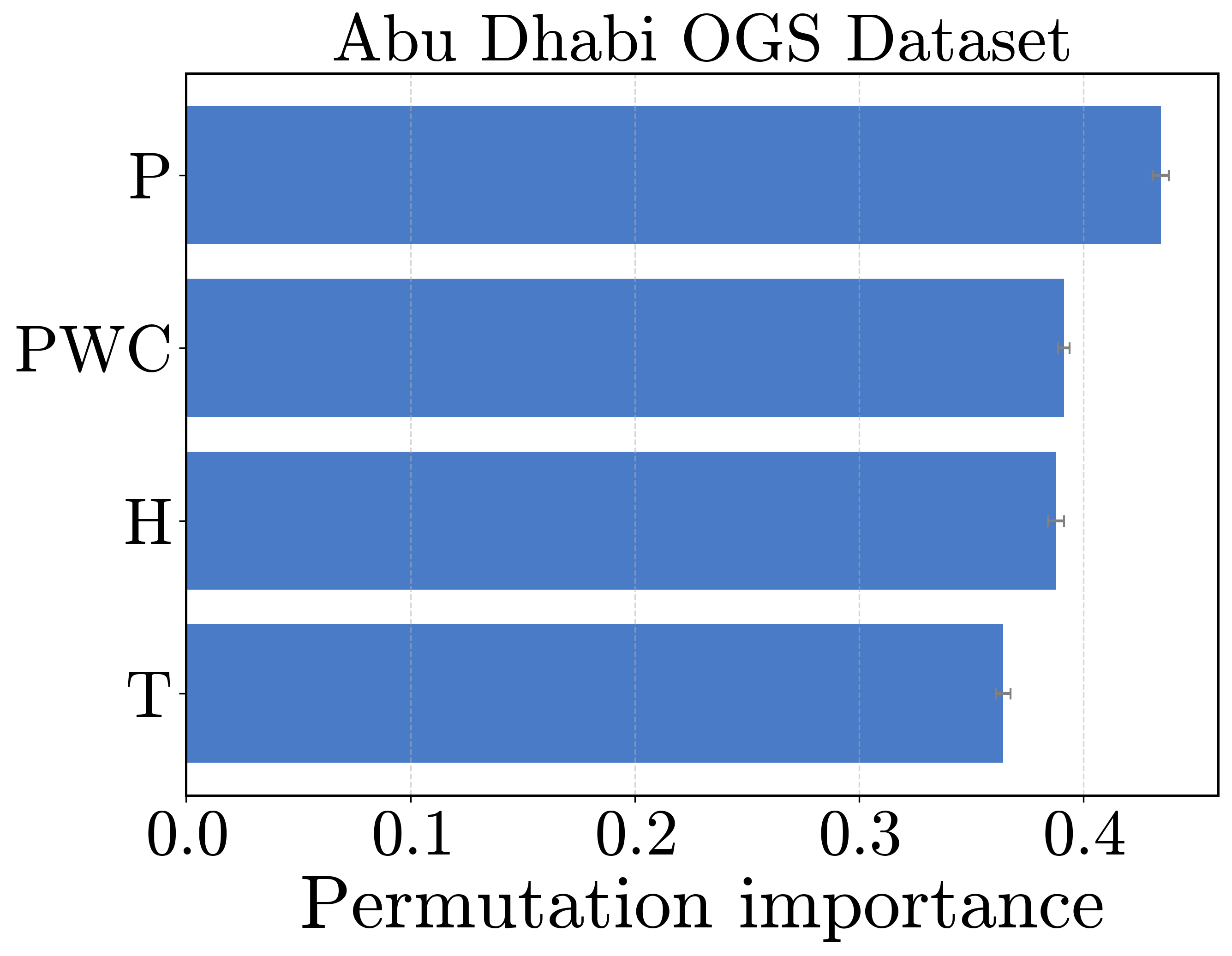}
\label{fig:import_an_abu}}

% Row 2
\subfloat[][\emph{}]
{\includegraphics[width=.35\textwidth]{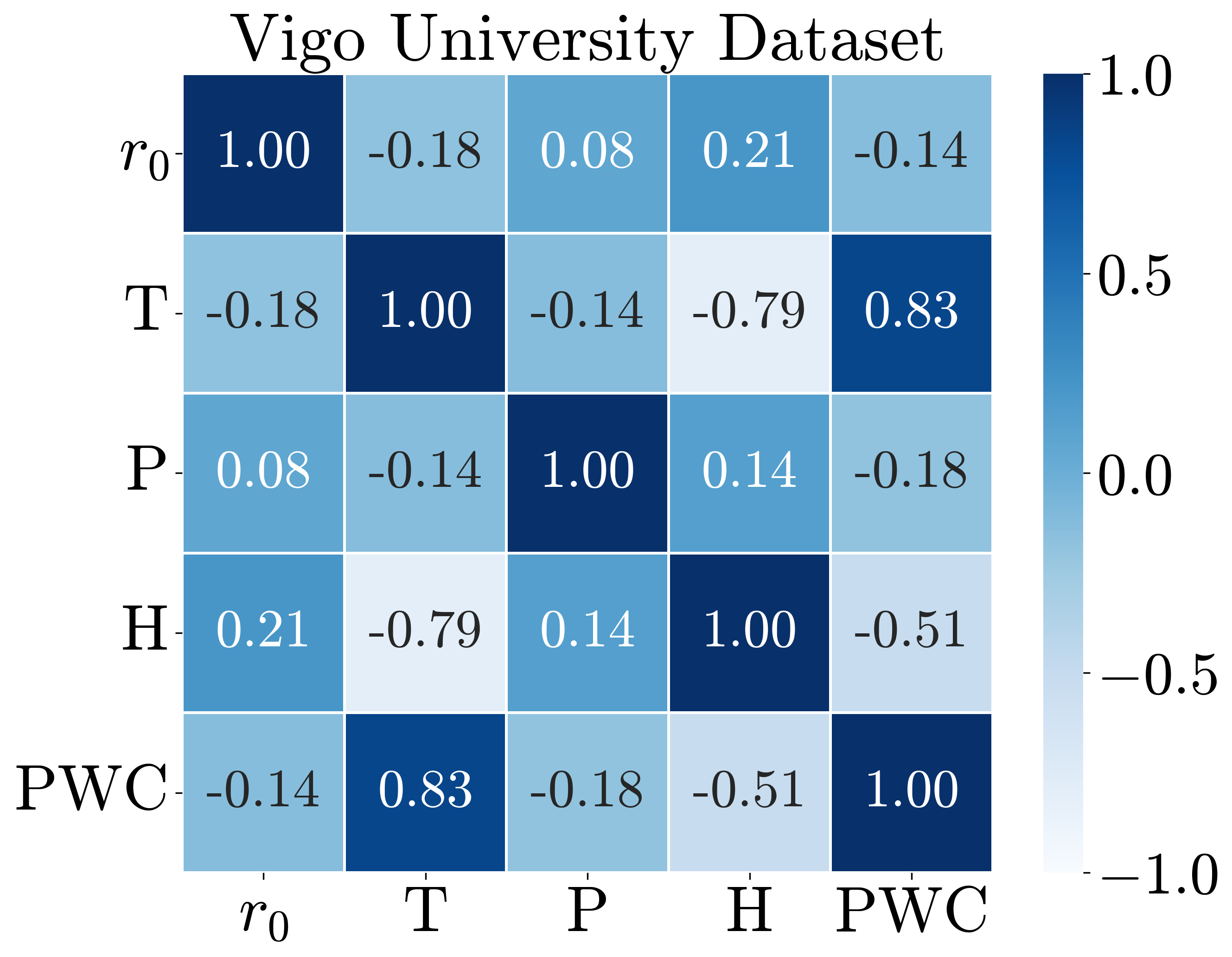}
\label{fig:corr_matrix_vigo}}
% \hfill
\subfloat[][\emph{}]
{\includegraphics[width=.35\textwidth]{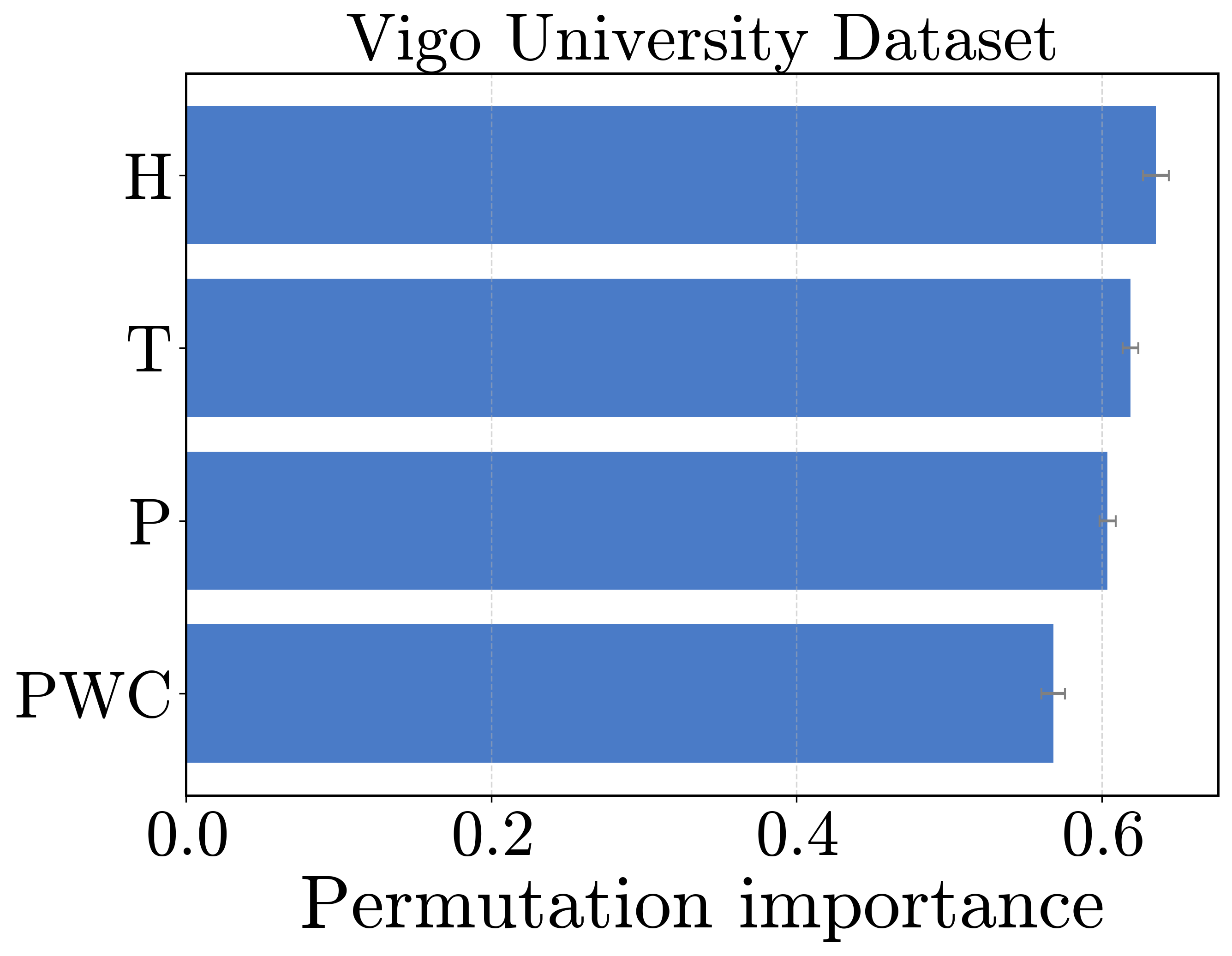}
\label{fig:import_an_vigo}}

% Row 3
\subfloat[][\emph{}]
{\includegraphics[width=.35\textwidth]{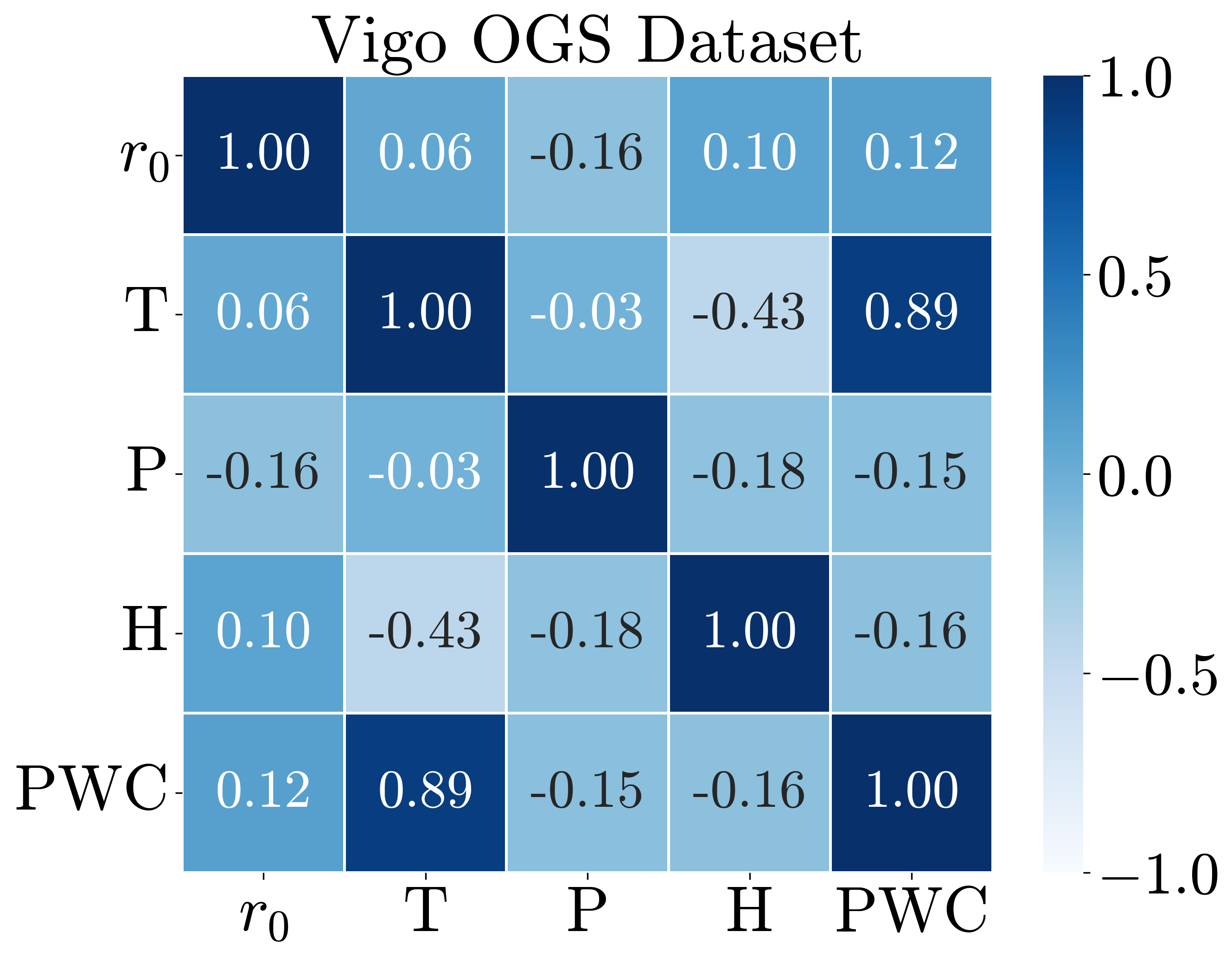}
\label{fig:corr_matrix_vigo_ogs}}
% \hfill
\subfloat[][\emph{}]
{\includegraphics[width=.35\textwidth]{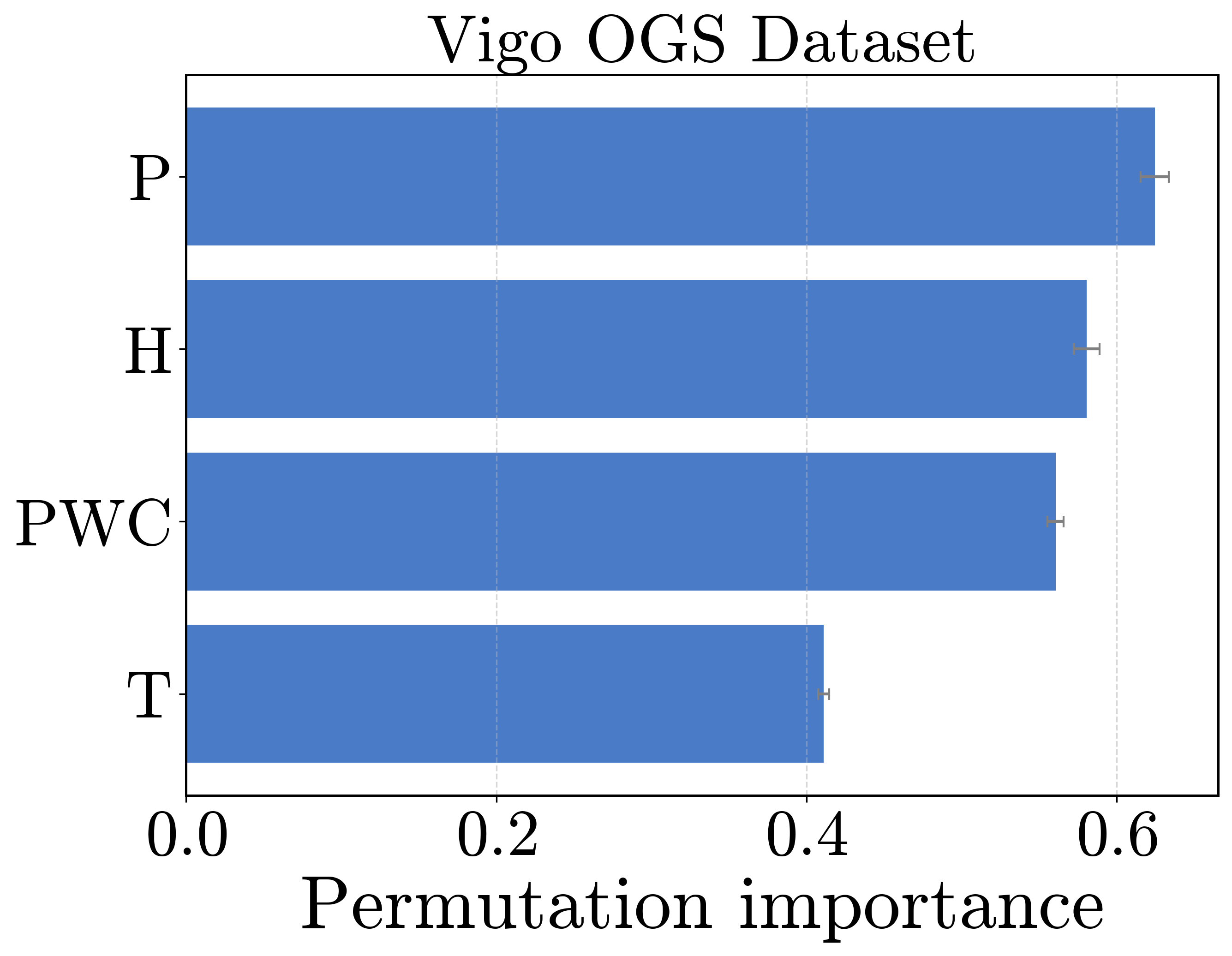}
\label{fig:import_an_vigo_ogs}}

% Row 4
\subfloat[][\emph{}]
{\includegraphics[width=.35\textwidth]{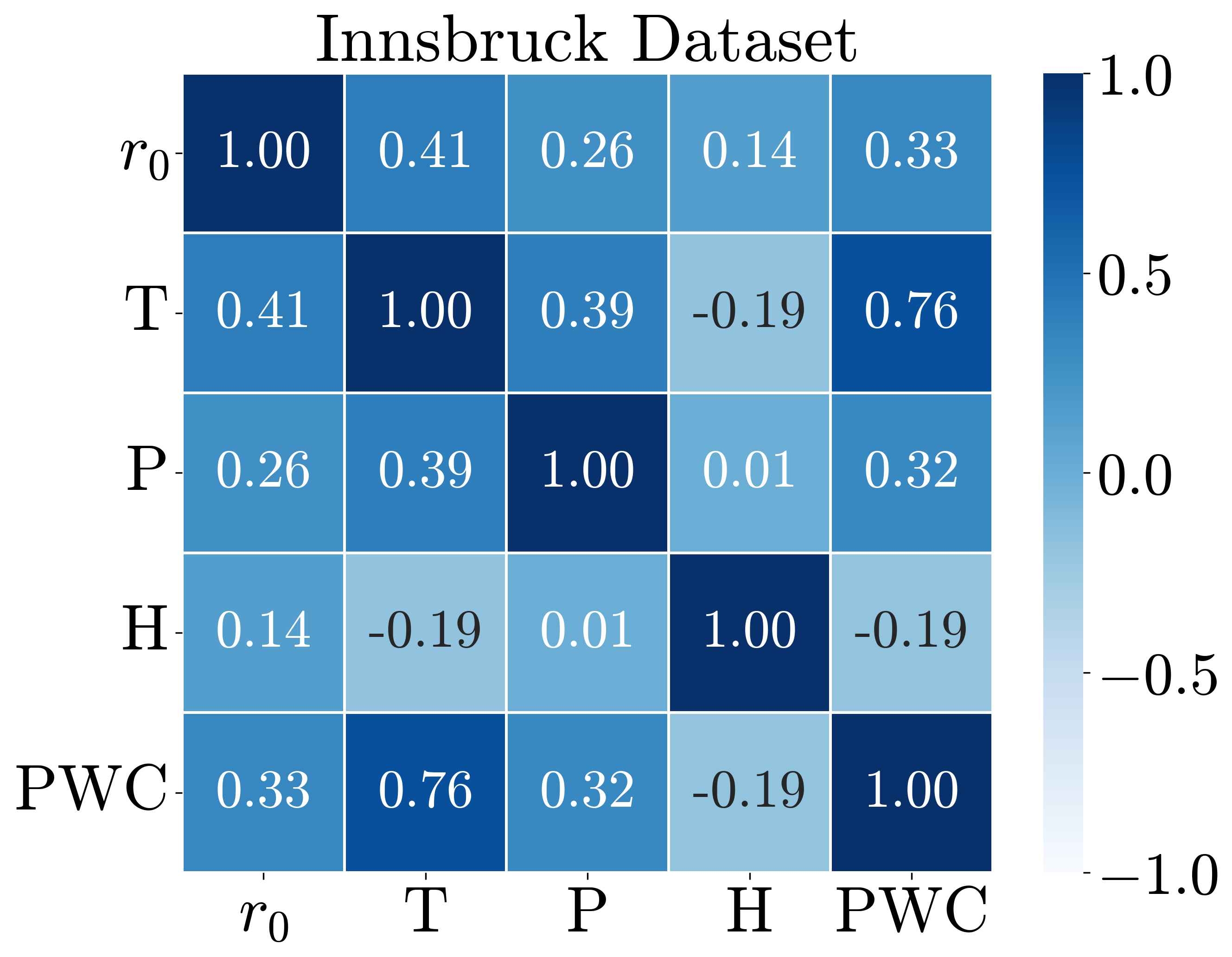}
\label{fig:corr_matrix_ibk}}
% \hfill
\subfloat[][\emph{}]
{\includegraphics[width=.35\textwidth]{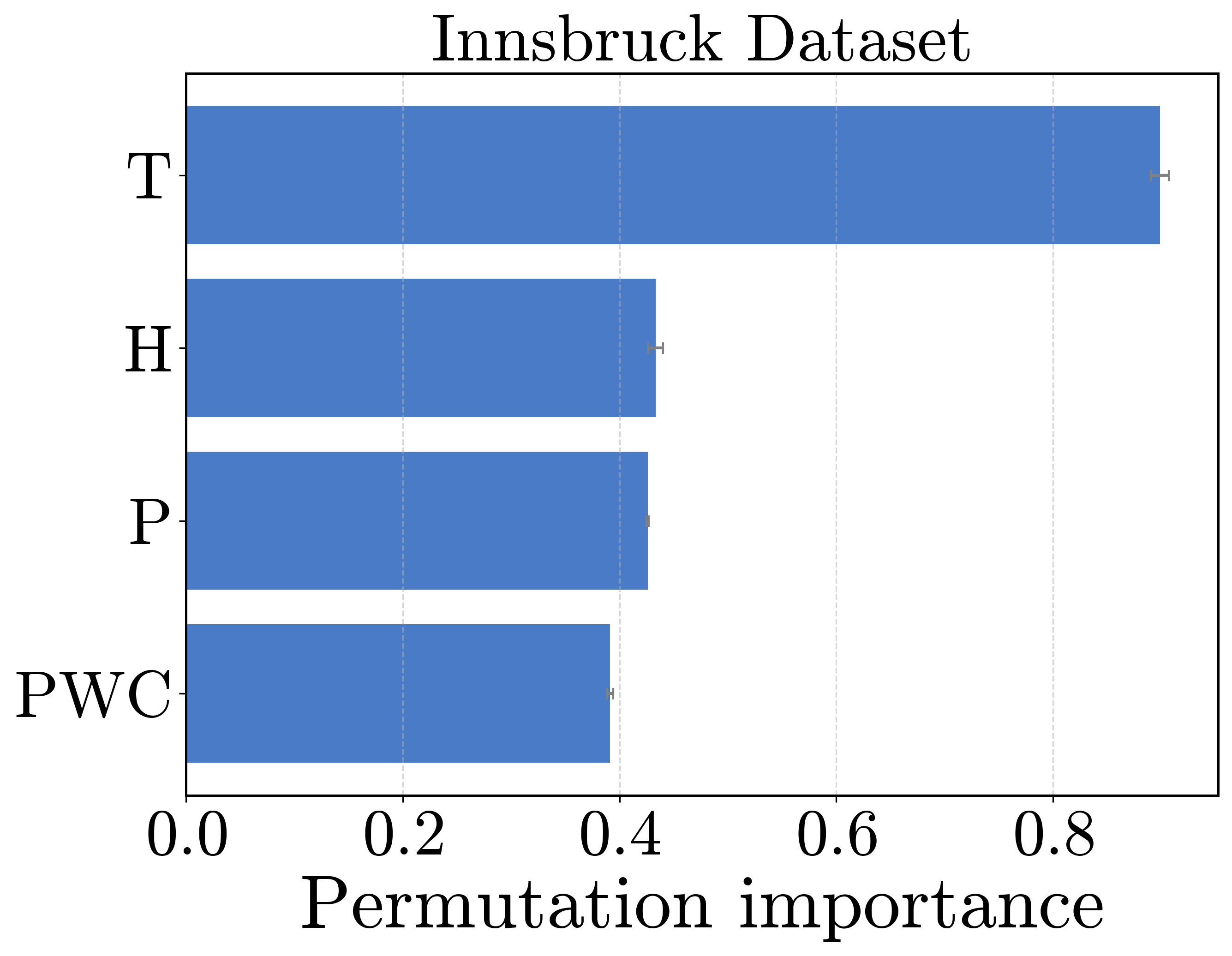}
\label{fig:import_an_ibk}}

\caption{\textbf{Correlation matrices and feature-importance analyses for the different datasets.} T = temperature; P = pressure; H = relative humidity; PWC = precipitable water column.}
\label{fig:motivation}
\end{figure*}

\subsection{A Data-Driven Approach}
\label{subsec:data_approach}

\noindent
Optical turbulence results from the coupled effects of temperature gradients, humidity, and wind shear, whose relationship with surface meteorological variables is nonlinear and strongly dependent on local atmospheric conditions. Therefore, inferring $r_0$ from standard ground-level meteorological measurements remains challenging. Analytic approaches generally require parameterized atmospheric profiles, which are suited for specific conditions and have limited transferability across different environments~\cite{chun2009mauna,bi2020estimating,cuevas2024combining}.
The complexity of this relationship is reflected in the datasets used in this study (Fig.~\ref{fig:motivation}). The correlation matrices (Figs.~\ref{fig:corr_matrix_abu},~\ref{fig:corr_matrix_vigo},~\ref{fig:corr_matrix_vigo_ogs},~\ref{fig:corr_matrix_ibk}) show no dominant linear relationship between an individual meteorological variable and the turbulence target. Similarly, preliminary feature-importance analysis using a Random Forest Regressor (Figs.~\ref{fig:import_an_abu},~\ref{fig:import_an_vigo},~\ref{fig:import_an_vigo_ogs},~\ref{fig:import_an_ibk}) indicates that predictive information is distributed across multiple meteorological variables (Supplementary Material, Sec.~\ref{si:exploratory}).
These observations motivate a supervised ML approach capable of learning nonlinear, multivariate relationships between readily available meteorological measurements and optical turbulence without imposing an explicit analytical mapping.

\subsection{Site Selection}
\label{sec:site_selection}

\noindent
The first task is to characterize the long-term turbulence conditions of a candidate optical ground station from routinely measured meteorological variables. Rather than predicting the instantaneous Fried parameter $r_0$, we consider the quantity directly relevant to site assessment: the distribution of turbulence regimes over an extended observation period. For a site $s$ with $N_s$ observations, this distribution is defined as:
\begin{equation}
    \mathbf{p}^s=(p_0^s,\ldots,p_{K-1}^s), \qquad p_k^s=\frac{1}{N_s}\sum_{i=1}^{N_s}\delta_{y_i,k},
\end{equation}
where $y_i$ denotes the turbulence regime associated with observation $i$, $\delta_{y_i,k}$ is the Kronecker delta, and $K$ the total number of regimes.

The continuous Fried parameter is discretized into five ordered classes (Tab.~\ref{tab:r0}) using the fixed bin edges:
\begin{equation}
    \mathcal{E} = [0,\, 3,\, 6,\, 12,\, 24,\, +\infty]~\mathrm{cm}.
\end{equation}
The corresponding bin edges form a geometric progression with ratio $2$. This non-uniform discretization reflects the nonlinear dependence of optical-link coupling efficiency into a single mode fiber in the strong turbulence regime ($D/r_0 \gg 1$)~\cite{andrews2005laser}:
\begin{align}
    \eta_\text{SMF} \approx \eta_0 \, \frac{1}{1 + \left(\frac{D}{r_0}\right)^{5/3} }.
\label{eq:coupling_efficiency}
\end{align}
Here, $\eta_0 = 0.81$ is the theoretical maximum SMF coupling efficiency for a perfectly flat plane wave, and $D$ is the telescope diameter. Consequently, changes in $r_0$ at low values produce larger variations in coupling efficiency than comparable changes at higher values. Finer resolution is therefore assigned to the strong-turbulence regime. The selected bin boundaries correspond to a coupling loss in decibels of approximately $5$~dB per interval (full derivation in Supplementary Material Sec.~\ref{si:theory_uncorrected}), making the discretization approximately uniform in terms of coupling-loss impact rather than in $r_0$.

Two complementary evaluation settings were considered. First, in the \emph{single-site} setting, training and testing were performed using data from the same site, assessing whether ground-level meteorological variables contain sufficient information to characterize local turbulence regimes. Second, in the \emph{cross-site} setting, models trained exclusively on data from the Abu Dhabi station were applied to previously unseen locations. This setting evaluates whether site turbulence distributions can be estimated before dedicated optical-turbulence instrumentation is deployed. No observations from the target sites were used during model development, including for preprocessing, hyperparameter selection, calibration, or the definition of class boundaries. Target-site meteorological measurements were used only when applying the trained model at inference time. The resulting evaluation therefore measures out-of-distribution generalization across geographical sites.

%--

\subsubsection{Datasets and features}
\label{subsec:data_site_selection}

\noindent
Measurements were collected at four stations across three geographically distinct regions: \emph{Abu Dhabi Quantum Optical Ground Station} (ADQOGS)~\cite{amairi2025versatile}, United Arab Emirates (desert climate; 19 months); Vigo University and Vigo OGS, Spain (coastal climate; 4 and 8 months, respectively); and Innsbruck University, Austria (continental climate; 10 months). All timestamps were converted from UTC to local standard time before feature generation. The input vector comprised four meteorological variables available at all sites: temperature, pressure, relative humidity, and precipitable water column. Missing observations were discarded during preprocessing.
For single-site experiments, these variables were augmented with month and sinusoidal encodings of day-of-year and time-of-day: 
\begin{equation}
    \{\sin\theta, \cos\theta\},\qquad \theta=2\pi\phi,
\end{equation}
where $\phi\in[0,1)$ is the normalised phase of the day of year or time of day. Specifically, 
\begin{align}
    \phi_{\mathrm{doy}}=\frac{\mathrm{DOY}-1}{365.25},
    \qquad
    \phi_{\mathrm{tod}}=\frac{h+m/60}{24},
\end{align}
where $\mathrm{DOY}$ is the calendar day of year, including leap days, and $h$ and $m$ are the local hour and minute respectively. For cross-site transfer, only the diurnal encoding was retained, avoiding the use of site-specific seasonal sampling patterns associated with measurements acquired over different periods of the year. The target turbulence parameter $r_0$ was measured at $500\,\mathrm{nm}$ using a c-DIMM system~\cite{jabet2021c}. The resulting five turbulence classes are reported in Tab.~\ref{tab:r0}.

\newcommand*{\tabindent}{ \hspace{-1mm}}
\newlength{\thickarrayrulewidth}
\setlength{\thickarrayrulewidth}{2.1\arrayrulewidth}
\renewcommand{\arraystretch}{1.25}
\setlength{\tabcolsep}{8pt}
\begin{table*}[t!]
\centering
\begin{tabular}{c c c c}
\thickhline
\textbf{Class} & \textbf{Turbulence level} & \textbf{$\bm{r_0}$ range (cm)} & \textbf{Physical meaning} \\
\hline
0 & Extreme & [0;3) &  Link Outage \\
%\hline
1 & Strong & [3; 6) &  AO Challenging \\
%\hline
2 & Moderate & [6; 12) &  Operational level \\
%\hline
3 & Weak & [12; 24) &  High performance \\
%\hline
4 & Negligible & [24; $+\infty$) &  Almost ideal collection \\
\thickhline
\end{tabular}
\caption{\textbf{Turbulence classes.} Definition of the five turbulence classes used as prediction targets.}
\label{tab:r0}
\end{table*}

%--

\subsubsection{Machine-learning model}

\noindent
Turbulence regimes were classified using an XGBoost gradient-boosted decision-tree ensemble~\cite{chen2016xgboost} with a multiclass probabilistic objective. To prevent temporal leakage caused by the strong autocorrelation of atmospheric turbulence, the data were split by complete observing nights rather than individual samples. 
For an input vector $\mathbf{x}$, the model provides class probabilities $P(y=k|\mathbf{x})$. The predicted site-level turbulence distribution was obtained by averaging these probabilities over all observations:
\begin{equation}
    \hat p_k=\frac{1}{N}\sum_{i=1}^{N}P(y=k|\mathbf{x}_i).
\end{equation}

The probabilities were calibrated using temperature scaling~\cite{guo2017calibration}. The calibration parameter was determined exclusively from the reference site and then applied unchanged to all cross-site experiments. The complete training and calibration procedure was repeated using four independent random seeds to assess robustness.

%--

\subsubsection{Evaluation metrics}

\noindent
Performance was evaluated primarily in terms of the site turbulence distribution. For the true and predicted distributions, $\mathbf{p}$ and $\hat{\mathbf{p}}$, respectively, we define the \emph{total variation distance} (TVD) and the corresponding distribution overlap as:

\begin{equation}
\begin{aligned}
    \mathrm{TVD}(\hat{\mathbf{p}},\mathbf{p}) &= \frac{1}{2}\sum_{k=0}^{K-1}|\hat p_k-p_k|\in[0,1], \\ 
    \mathrm{Overlap} &= 100(1-\mathrm{TVD})~\%.
\end{aligned}    
\end{equation}

As a benchmark for the cross-site experiments, the climatological distribution of the reference site was used to predict each target-site distribution. The resulting prior overlap provided a baseline against which the learned model was evaluated. Because the turbulence classes are ordered, we additionally report the first Wasserstein distance (Earth Mover's Distance, $W_1$)~\cite{rubner2000earthmover}, expressed in centimetres of $r_0$ (Supplementary Material, Sec.~\ref{si:metrics_site_selection}). While TVD measures the total probability mass assigned differently across classes, $W_1$ accounts for the distance over which probability mass is displaced.

%--

\subsubsection{Results}

\noindent
We first investigated whether ground-level meteorological measurements contain sufficient information to characterize local turbulence regimes. In the single-site setting (Tab.~\ref{tab:single_site_result}), the predicted distributions achieve overlaps between $84.9\%$ and $92.6\%$ across the four sites. The climatological baseline already provides a strong reference, outperforming the learned model in ADQOGS, Innsbruck University, and Vigo OGS datasets, while at Vigo University dataset the two are comparable within the seed-to-seed spread. These results indicate that the meteorology-driven model can reproduce the local turbulence climatology using only ground-level data, although its estimate varies between sites.

\begin{table*}[htbp]
\centering
\begin{tabular}{lcccc}
\thickhline
\textbf{Site} & \textbf{Overlap (\%)} & $\bm{W_1}$ \textbf{(cm)} & \textbf{P. overlap (\%)} & \textbf{P. $\bm{W_1}$ (cm)} \\
\hline
%\hline
ADQOGS                & $84.9 \pm 2.3$ & $0.99 \pm 0.12$ & $97.3 \pm 0.4$ & $0.17 \pm 0.06$ \\
%\hline
Innsbruck University  & $86.8 \pm 2.4$ & $0.66 \pm 0.14$ & $94.1 \pm 1.5$ & $0.30 \pm 0.13$ \\
%\hline
Vigo OGS              & $92.6 \pm 0.9$ & $0.44 \pm 0.12$ & $96.6 \pm 0.3$ & $0.30 \pm 0.09$ \\
%\hline
Vigo University       & $91.6 \pm 5.6$ & $0.50 \pm 0.24$ & $89.3 \pm 1.6$ & $0.47 \pm 0.18$ \\
\thickhline
\end{tabular}
\caption{\textbf{Results of the single-site setting.} The columns report the overlap and first Wasserstein distance of the predicted site turbulence distributions, together with the corresponding climatological prior (P.) metrics. Values are reported as mean $\pm$ standard deviation over four random seeds.}
\label{tab:single_site_result}
\end{table*}

\begin{table*}[htbp]
\centering
\begin{tabular}{lcccc}
\thickhline
\textbf{Site} & \textbf{Overlap (\%)} & $\bm{W_1}$ \textbf{(cm)} & \textbf{P. overlap (\%)} & \textbf{P. $\bm{W_1}$ (cm)} \\
\hline
%\hline
Innsbruck University       & $91.5 \pm 0.1$ & $0.45 \pm 0.02$ & $65.4$ & $2.34$ \\
%\hline
Vigo OGS                   & $79.1 \pm 0.5$ & $1.33 \pm 0.03$ & $83.0$ & $0.91$ \\
%\hline
Vigo University            & $89.6 \pm 0.2$ & $0.72 \pm 0.03$ & $52.6$ & $2.96$ \\
\thickhline
\end{tabular}
\caption{\textbf{Results of the cross-site setting.} The first two columns report the overlap and first Wasserstein distance of the predicted target-site distributions; the last two report the corresponding metrics for the climatological prior (P.) derived from the reference site. Values for the learned model are reported as mean $\pm$ standard deviation over four random seeds.}
\label{tab:cross_site_result}
\end{table*}

We next assessed cross-site transfer by training the model exclusively on data from the Abu Dhabi dataset and evaluating it at the independent target sites (Tab.~\ref{tab:cross_site_result}). At Vigo University and Innsbruck University datasets, the model reproduces the observed turbulence-regime distributions with overlaps of $89.6 \%\pm 0.2\%$ and $91.5\% \pm 0.1\%$, respectively. The corresponding Wasserstein distances are $0.72 \pm 0.03~\mathrm{cm}$ and $0.45 \pm 0.02~\mathrm{cm}$ of $r_0$, compared with $2.96~\mathrm{cm}$ and $2.34~\mathrm{cm}$ for the climatological benchmark. The higher overlaps and lower Wasserstein distances at both sites indicate that the meteorology-driven model captures site-dependent differences in turbulence-regime distributions that are not represented by the reference-site climatology. \\
For the Vigo OGS dataset, the model achieves $79.1\% \pm 0.5\%$ overlap and a Wasserstein distance of $1.33\ \pm\ 0.03~\mathrm{cm}$. Although this corresponds to substantial agreement with the observed distribution, it does not improve upon the climatological benchmark, which yields $83.0\%$ overlap and $0.91~\mathrm{cm}$. To assess whether the reduced transfer performance was associated with a greater distributional mismatch between the training and target sites, we compared the marginal distributions of the four meteorological predictors at each target site with those at Abu Dhabi. Across these predictors, Vigo OGS exhibits no systematically larger marginal shift than the other target sites (Supplementary Material, Fig.~\ref{fig:si_input_distributions}). The reduced transfer performance is therefore not readily explained by a larger marginal input shift. This finding highlights a limitation of cross-site transfer: similarity in marginal meteorological distributions alone does not ensure transferability. Site-dependent relationships between ground-level meteorology and optical turbulence may also contribute, although the marginal comparison alone cannot establish their role. \\
Per-sample classification metrics are reported in the Supplementary Material (Sec.~\ref{si:metrics_site_selection}, Tab.~\ref{tab:si_persample_metrics_site_selection}). Cross-site accuracy values range from $0.43$ to $0.55$, and macro-$F_1$ from $0.21$ to $0.25$, reflecting the domain shift between sites and the strong class imbalance. The model is therefore not intended as a per-sample classifier across sites; its value lies in reproducing the aggregate regime distribution. These metrics are secondary to the distributional measures, which directly quantify the objective of the site-assessment task.
%--

\subsubsection{Application to a site without turbulence measurements}

\begin{figure}[htbp]
    \centering
    \includegraphics[width=\linewidth]{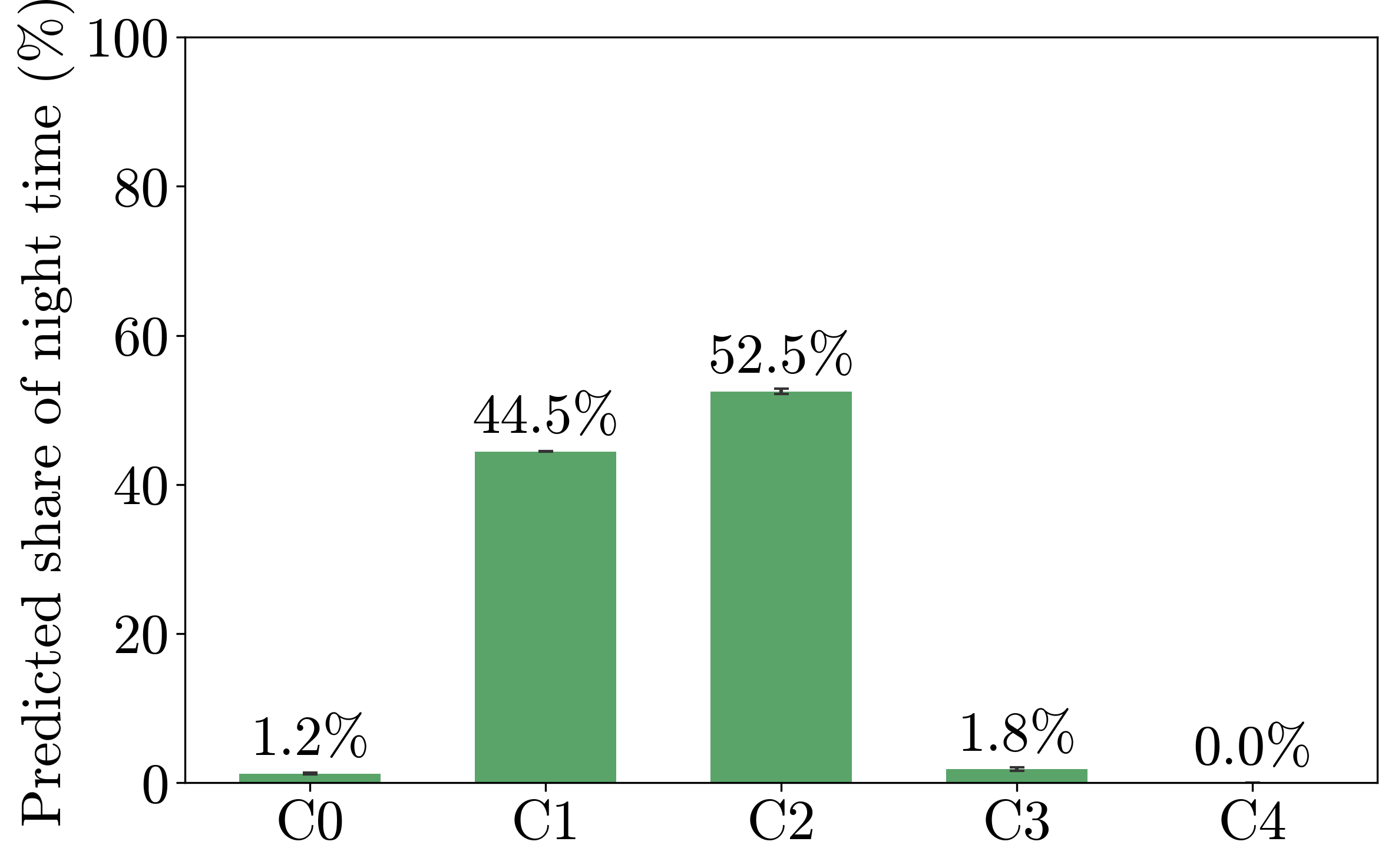}
    \caption{\textbf{Predicted turbulence-regime distribution at Waterloo University.} The histogram is obtained by applying the ADQOGS-trained cross-site classifier to the local meteorological record. Bars show the mean calibrated class probability over four seeds; error bars denote the standard deviation over seeds. No measured $\rzero$ is available at this site, so the prediction is not benchmarked.}
    \label{fig:waterloo}
\end{figure}

\noindent
The intended application of the site-assessment model is the preliminary evaluation of candidate OGS sites for which meteorological records are available but optical turbulence measurements have not yet been acquired. In this setting, the model estimates the relative occurrence of turbulence regimes from local meteorological data alone, providing information to support site selection before dedicated turbulence monitoring is established. The station at the University of Waterloo, Canada, provides an example of this deployment scenario, as all four meteorological predictors were available but no $\rzero$ measurements.
The dataset was acquired between March and November 2026 and, following the preprocessing described in Sec.~\ref{subsec:data_site_selection}, comprises $98,419$ samples over $176$ nights. The ADQOGS-trained classifier and its calibration temperatures were applied without modification, and the predicted regime distribution was averaged across the four seeds (Fig.~\ref{fig:waterloo}). The model predicts $\rzero\geq6$~cm (classes 2--4) for $54.3\%$ of the night-time record, with most of the remaining probability assigned to the strong-turbulence class ($44.5\%$).
The distribution in Fig.~\ref{fig:waterloo} is thus the output available to a prospective user; a meteorology-based estimate of the relative occurrence of turbulence regimes over the sampled period. Such estimates could support preliminary comparisons among candidate sites and help prioritize subsequent turbulence-measurement campaigns.

Unlike the experiments reported in Tab.~\ref{tab:cross_site_result}, these predictions cannot be benchmarked against measurements. In the absence of measured $\rzero$, neither the overlap nor the Wasserstein distance $W_1$ can be evaluated. The empirical support for these estimates is therefore limited to the transfer performance demonstrated at the instrumented sites; their accuracy at Waterloo remains unverified. Furthermore, since the model was trained exclusively on samples with valid $\rzero$ measurements, its predictions should be interpreted as the regime distribution expected under observable conditions. Future $\rzero$ measurements at Waterloo would enable prospective validation of the estimated distribution.

\subsection{Intra-night turbulence forecasting for station orchestration}
\label{sec:intranight}

% \subsubsection{Problem formulation}

\noindent
The second task is to forecast the intra-night evolution of atmospheric turbulence to support operational OGS scheduling. In a future network of geographically distributed OGSs, multiple stations may have simultaneous visibility of a satellite during a given pass. An orchestration system must therefore determine which station should be selected for communication, taking into account the expected observing conditions at each location. Forecasting turbulence evolution can support this decision by anticipating how the optical conditions at individual stations will change throughout the night.
At the beginning of an observing night, an initial turbulence history is available, whereas atmospheric conditions during subsequent satellite passes are unknown. The initial observations are therefore used to forecast turbulence over the remainder of the night. Two complementary outputs are generated by separate models: (i) a quantitative forecast of the future Fried-parameter trajectory, providing an estimate of the expected observing conditions at each forecast lead, and (ii) a categorical forecast of the overall night evolution, classified as improving, stable, or deteriorating relative to the initial conditions. Together, these forecasts provide complementary information that can support station selection and scheduling as the night progresses.

%--

\subsubsection{Datasets and features}

\noindent
The forecasting analysis used data from the Abu Dhabi station, which provides the longest observational record among the four sites, spanning 19 months. The forecasting unit is the observing night, defined in local standard time, with measurements acquired before local noon assigned to the preceding night. Within retained nights, missing measurements were handled using a lead-specific validity mask, allowing intermittent gaps to reduce the number of supervised forecast steps without requiring the entire night to be discarded.
For each retained night, the models use the first two hours of observations to predict the subsequent evolution of $r_0$ at ten-minute intervals, over a forecast horizon of up to six hours. The two-hour input window provides sufficient temporal context while preserving several hours for subsequent scheduling decisions. This choice is supported by an internal comparison of one-, two-, and three-hour input windows and by the independent analysis of Ref.~\cite{medlej2026short}, which found no systematic benefit from extending the observation history beyond two hours. The six-hour forecast horizon was selected to cover the timescale relevant to same-night scheduling. 

The two models use different feature sets. The quantitative forecaster uses the two-hour $r_0$ history, the median $r_0$ of the preceding night, two scalar climatological summaries, and the elapsed time since sunset. The climatological summaries are the mean increment over the six-hour forecast horizon and the terminal increment at six hours, both estimated exclusively from the training data. Concurrent meteorological variables were excluded, as preliminary experiments showed no measurable improvement when these variables were added to the recent turbulence history. 

The directional classifier instead uses four night-level features: the median $r_0$ of the preceding night, the median $r_0$ during the initial observation window, and the pre-sunset slopes of surface temperature and relative humidity.

%--

\subsubsection{Machine-learning model}

\noindent
The quantitative forecaster is a sequence-to-sequence \emph{long short-term memory} (LSTM) network \cite{hochreiter1997lstm} that predicts the increment of the Fried parameter relative to its most recent observation. Denoting the network output at lead $\tau$ by $\widehat\Delta\rzero^{\mathrm{LSTM}}(t + \tau \, | \,t)$, the corresponding trajectory is reconstructed as:

\begin{equation}
    \hat \rzero^{ \mathrm{LSTM}}(t + \tau) =\rzero(t) + \widehat\Delta\rzero^{\mathrm{LSTM}}(t + \tau \, | \,t).
\end{equation}

The network also produces quantile outputs used to estimate predictive uncertainty. The LSTM was evaluated against two reference predictors. The first is a persistence forecast, which assumes that turbulence remains unchanged throughout the forecast horizon:

\begin{equation}
\hat r_0^{\mathrm{pers}}(t+\tau)=r_0(t).
\end{equation}

The second is a climatological forecast, which augments persistence with a season- and lead-dependent drift:

\begin{equation}
    \hat{\rzero}^{\,\mathrm{clim}}(t+\tau) = \rzero(t) + \bar\delta_{\beta,\tau},
\end{equation}
where $\bar\delta_{\beta,\tau}$ is the mean increment at lead $\tau$ for day-of-year bin $\beta$, estimated exclusively from the training data. Architectural and training details are provided in the Supplementary Material (Sec.~\ref{si:intranight}).

The directional forecast is formulated as a three-class classification problem. Let $c_{\mathrm{hist}}$ denote the turbulence regime associated with the median $r_0$ during the initial observation window, and let $c_{\mathrm{rest}}$ denote the regime associated with the median $r_0$ over the remainder of the night. The target class is $\mathcal{C}=\{\mathrm{DEGRADE},\,\mathrm{STABLE},\,\mathrm{IMPROVE}\}$, assigned according to the sign of $(c_{\mathrm{rest}}-c_{\mathrm{hist}})$, using the regime definitions in Sec.~\ref{subsec:data_site_selection}. A positive difference corresponds to \textsc{IMPROVE}, whereas a negative difference corresponds to \textsc{DEGRADE}. Classification was performed using a Random Forest \cite{breiman2001random} with $T=400$ trees. The predicted class probabilities and final classification are given by:

\begin{equation}
\begin{aligned}
    \hat{p}_{\mathrm{RF}}(c \, | \, \mathbf{x}_{\mathrm{RF}}) = \frac{1}{T}\sum_{t=1}^{T} p_{t}(c \, | \, \mathbf{x}_{\mathrm{RF}}),
    \\
    \hat{c}_{\mathrm{RF}} = \operatorname*{arg\,max}_{c \in \mathcal{C}}\; \hat{p}_{\mathrm{RF}}(c \, | \, \mathbf{x}_{\mathrm{RF}}),
\end{aligned}    
\end{equation}
where $p_t$ denotes the class-probability distribution of tree $t$.

The two models were trained and evaluated independently. To enable a direct comparison, the LSTM trajectory was also converted into a directional prediction by assigning the median predicted $r_0$ over the forecast horizon to a turbulence regime and comparing it with the initial regime. Model agreement is defined as a match between this trajectory-derived direction and the Random Forest prediction. The two models thus provide complementary assessments of the expected night evolution, with their agreement serving as an additional operational confidence signal.

%--

\subsubsection{Evaluation and metrics}

\noindent
All evaluations used leakage-free, night-based data splitting, with each night assigned exclusively to one partition. Quantitative forecasts were evaluated using an expanding-window walk-forward protocol with four chronological folds, ensuring that training data always preceded the corresponding test data. Model hyperparameters were held fixed across folds; within each fold, input standardisation, climatological estimates, early stopping, and predictive-band calibration used only nights from the training block. LSTM forecasts were ensemble-averaged over four training seeds. Quantitative performance was assessed using the \emph{mean absolute error} (MAE) and the \emph{median relative error} (MRE) between predicted and measured $r_0$. Persistence and climatology served as reference baselines. Directional performance was evaluated using macro-$F_1$, accuracy, and per-class recall. Degradation recall is reported separately because missed deterioration is of greater operational relevance than incorrect stable or improving predictions.

%--

\subsubsection{Results}

\begin{figure*}[htbp]
    \centering
    \includegraphics[width=0.75\linewidth]{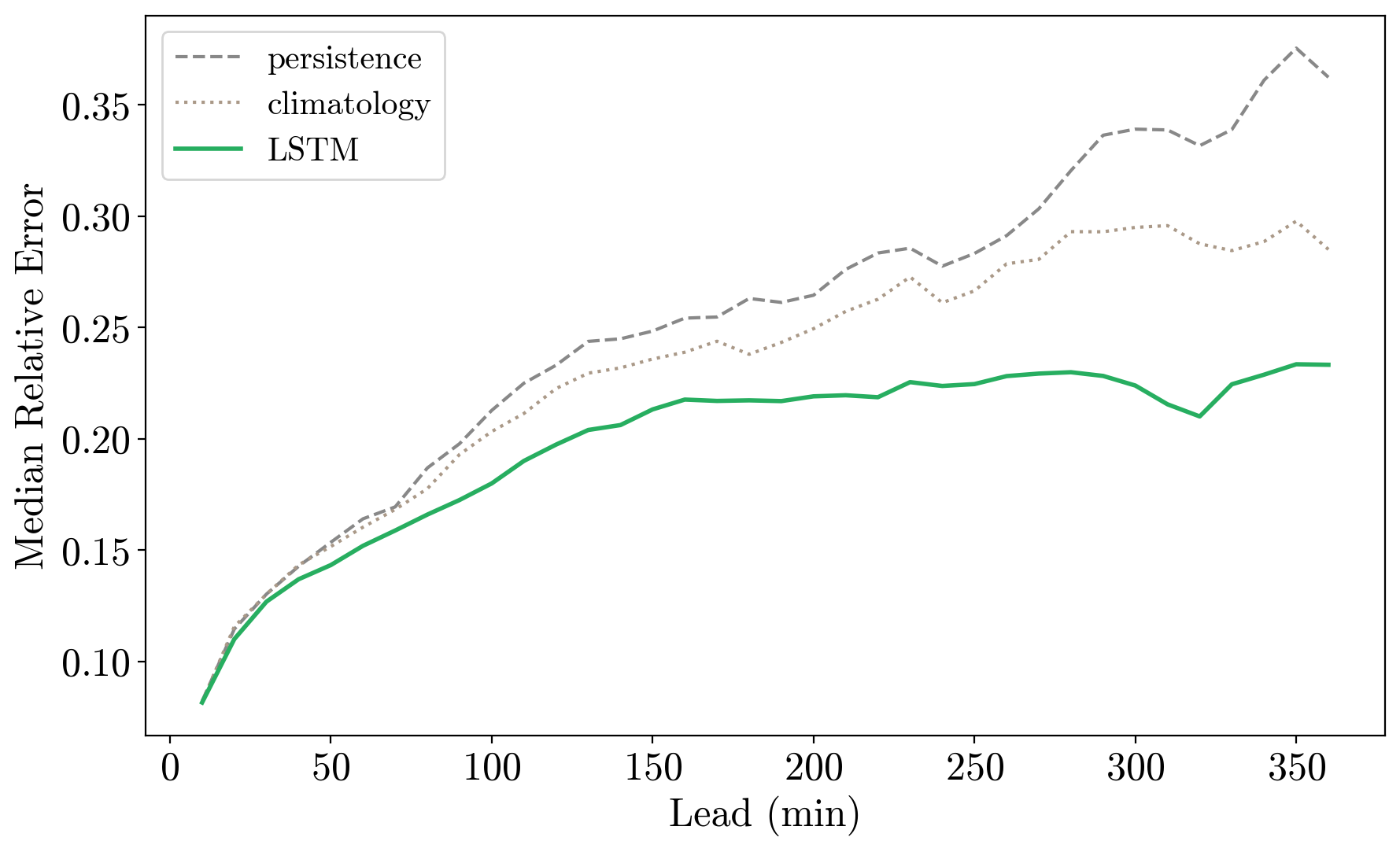}
    \caption{\textbf{Intra-night evolution of the Fried parameter.} Evolution of the \emph{median relative error} (MRE) of the $\rzero$ forecast with lead time for the LSTM model and the two reference predictors: persistence (last observed $\rzero$ held constant) and climatology (day-of-year climatological evolution fitted on training nights). The LSTM curve is the median (50th-percentile) output of the quantile LSTM, averaged over an ensemble of four independently initialised training runs. Its error was evaluated on held-out test nights and pooled across the four walk-forward cross-validation folds, weighted by the number of test windows in each fold. At the shortest lead (10 min), the three predictors are practically indistinguishable (MRE $\approx 0.08$), because $\rzero$ has barely changed from its last observed value. Beyond that, the baselines' errors keep growing, reaching 0.29 (climatology) and 0.36 (persistence) at the 6 h lead, whereas the LSTM's error levels off between 0.21 and 0.23 after roughly 2.5 h. At a 3 h lead, the LSTM's relative error is about $17\%$ and $9\%$ below persistence and climatology, and at 6 h about $36\%$ and $18\%$.}
    \label{fig:orch_MRE}
\end{figure*}

\noindent
At the shortest forecast lead of 10 min, all three predictors achieve a similar MRE of approximately $0.08$ (Fig.~\ref{fig:orch_MRE}), reflecting the limited variation in $\rzero$ over such a short interval. At longer, operationally relevant forecast horizons, the LSTM outperforms both persistence and climatology. For forecast leads up to three hours, it achieves an MAE of $1.42\,\mathrm{cm}$, corresponding to reductions of approximately $14\%$ and $10\%$ relative to persistence and climatology, respectively (Tab.~\ref{tab:orch_quant}). Over the full six-hour horizon, the MAE increases only slightly to $1.55\,\mathrm{cm}$, while the baselines degrade more rapidly, resulting in reductions of approximately $21\%$ and $16\%$, respectively. The advantage is also reflected in the median relative error, with the gap widening with lead time: at three hours, the LSTM's MRE is approximately $17\%$ and $9\%$ lower than that of persistence and climatology, respectively, increasing to $36\%$ and $18\%$ at six hours (Fig.~\ref{fig:orch_MRE}). The model additionally provides empirically calibrated predictive uncertainty. The central $80\%$ prediction interval achieves an empirical coverage of $0.78$--$0.84$ across the six-hour forecast horizon, while the lower predictive bound achieves a one-sided coverage of $0.90$ against a nominal level of $0.90$ ($0.91$ for leads up to three hours, decreasing to $0.86$ at six hours). The model therefore provides both a point estimate of future turbulence and a quantitative characterization of forecast uncertainty.

For the directional task, the Random Forest achieves a macro-$F_1$ of $0.62$, an accuracy of $0.73$, and a degradation recall of $0.44$, substantially outperforming the majority-class baseline in macro-$F_1$ and degradation recall (Tab.~\ref{tab:orch_dir}). This always-STABLE baseline assigns every night to the most frequent class, STABLE. By construction, its degradation recall is zero and its accuracy ($0.71$) equals the fraction of STABLE nights, so it marks the floor that any directional model with real skill must exceed. The directional prediction obtained by discretizing the LSTM trajectory reaches a comparable macro-$F_1$ ($0.60$), with higher accuracy ($0.79$) and degradation recall ($0.53$), whereas the Random Forest identifies improving nights more reliably. The two models therefore capture complementary aspects of the intra-night evolution.

\iffalse
\begin{table}[htbp]
\centering
\caption{Quantitative $r_0$ forecasting performance under four-fold walk-forward evaluation. Metrics are averaged over forecast leads up to three and six hours.}
\label{tab:orch_quant}
\begin{tabular}{lcccccc}
\thickhline
\multirow[c]{2}{*}{\centering \textbf{Forecast}}  & \multicolumn{2}{c}{\textbf{MAE (cm)}} & \multicolumn{2}{c}{\textbf{MRE}} & \multicolumn{2}{c}{$\bm{\rho}$} \\
\cline{2-3} \cline{4-5} \cline{6-7}
& $\leq 3$\,h & $\leq 6$\,h & $\leq 3$\,h & $\leq 6$\,h & $\leq 3$\,h & $\leq 6$\,h \\
\hline
%\hline
Persistence        & 1.65 & 1.96 & 0.20 & 0.25 & 0.56 & 0.46 \\
Climatology        & 1.58 & 1.84 & 0.19 & 0.23 & 0.57 & 0.46 \\
LSTM (median)      & 1.42 & 1.55 & 0.17 & 0.20 & 0.59 & 0.47 \\
\thickhline
\end{tabular}
\end{table}
\fi

\begin{table}[htbp]
\centering
%\begin{tabular}{lcccc}
\begin{tabular*}{\columnwidth}{@{\extracolsep{\fill}}lcccc@{}}
\thickhline
\multirow[c]{2}{*}{\centering \textbf{Forecast}}  & \multicolumn{2}{c}{\textbf{MAE (cm)}} & \multicolumn{2}{c}{\textbf{MRE}} \\
\cline{2-5}
& $\leq 3$\,h & $\leq 6$\,h & $\leq 3$\,h & $\leq 6$\,h  \\
\hline
%\hline
Persistence        & 1.65 & 1.96 & 0.20 & 0.25  \\
Climatology        & 1.58 & 1.84 & 0.19 & 0.23  \\
LSTM (median)      & 1.42 & 1.55 & 0.17 & 0.20  \\
\thickhline
%\end{tabular}
\end{tabular*}
\caption{\textbf{Quantitative forecasting performance.} Metrics are averaged over forecast leads up to three and six hours.}
\label{tab:orch_quant}
\end{table}

\begin{table}[htbp]
\centering
%\begin{tabular}{lccc}
\begin{tabular*}{\columnwidth}{@{\extracolsep{\fill}}lccc@{}}
%\begin{tabular}{p{4.0cm}p{2.0cm}p{1.5cm}p{2.0cm}}
\thickhline
\textbf{Model} & \textbf{Macro-$\bm{F_1}$} & \textbf{Acc.} & \textbf{Degrade rec.} \\
\hline
%\hline
Always-STABLE      & 0.28 & 0.71 & 0.00 \\
Trajectory-implied & 0.60 & 0.79 & 0.53 \\
Random Forest      & 0.62 & 0.73 & 0.44 \\
\thickhline
%\end{tabular}
\end{tabular*}
\caption{\textbf{Directional forecasting performance.} The results are relative to the initial two-hour observation window, on the 146 test nights covered by both models.}
\label{tab:orch_dir}
\end{table}

The results should be interpreted in light of two limitations. First, the forecasting framework was evaluated exclusively using observations from the Abu Dhabi station, and its generalisability to sites with different atmospheric conditions remains to be established. Second, although both models outperform their respective reference predictors, the achieved performance does not eliminate the uncertainty associated with intra-night turbulence evolution. The forecasts therefore provide an indication of expected atmospheric conditions rather than a deterministic representation of their future evolution.

\section{From turbulence to secure key rate}
\label{sec:keyrate}

\noindent
The broader objective of this framework is to support site selection and operational scheduling for free-space quantum networks. To relate the predicted atmospheric conditions to communication performance, we consider quantum key distribution as a representative application and use the \emph{secure key rate} (SKR) as an operational metric. Specifically, we analyse an adaptive-optics-assisted decoy-state BB84 downlink, extending the uncorrected coupling law of Eq.~\eqref{eq:coupling_efficiency} to a corrected receiver.
The model is reduced-order, turbulence enters through $\rzero$ alone, and the coupling is described by its mean; the full derivation is given in the Supplementary Material (Secs.~\ref{si:theory_corrected}, \ref{si:keyrate}, \ref{si:theory_keyrate}).
We restrict the AO error model to fitting, aliasing, and temporal (servo-lag) errors~\cite{marulanda2024analysis}. These are among the principal terms in standard AO error budgets and can constitute the majority of the residual phase variance in representative systems; for example, published error budgets report fractions of approximately $60–90\%$ for these three contributions combined~\cite{poyneer2016performance,sinquin2020sky}. Other system-dependent terms, such as measurement noise, anisoplanatism, and calibration or non-common-path errors, are neglected because the present analysis is not tied to a specific AO implementation.
An AO system correcting $\nr$ radial Zernike orders at closed-loop frequency $\fAO$ leaves a residual phase error after the correction. The total error budget can be expressed as:

\begin{equation}
\sphi = \Big(\frac{\Dsys}{\rzero}\Big)^{5/3},
\label{eq:error_budget}
\end{equation}

with, 

\begin{equation}
\Dsys \equiv \Big[\,1.35\,\Delta_J\,D^{5/3}
      + 28.4\,\Big(\tfrac{0.852\,\bar v}{\fAO}\Big)^{5/3}\Big]^{3/5}.
\label{eq:dsys}
\end{equation}

Here, the first term collects fitting and aliasing for $J=(\nr+1)(\nr+2)/2$ corrected modes, and the second is the temporal error at closed-loop frequency $\fAO$, with $\bar v$ the turbulence-weighted wind speed. $\Dsys$ is the seeing scale at which the corrected receiver delivers a Strehl ratio of $1/e$. Hence, the mean coupling is:

\begin{equation}
    \etasmf=\eta_0\,e^{-\sphi}=\eta_0\exp[-(\Dsys/\rzero)^{5/3}]
\end{equation}

For decoy-state BB84, the pass-averaged secure key rate is proportional to the mean transmittance away from the background-limited threshold. It therefore inherits the exponential dependence of the mean coupling efficiency on $\rzero^{-5/3}$, yielding:

\begin{equation}
\ln\overline{\mathrm{SKR}} =
\ln\!\big(\Rrep\,q\,\mu\,C\,\etastat\,\eta_{0}\,\etadet\big)
\;-\;\Big(\frac{\Dsys}{\rzero}\Big)^{5/3}.
\label{eq:arrhenius}
\end{equation}

The above equation is an Arrhenius-type relation in which the log key rate is linear in $\rzero^{-5/3}$ with slope $-\Dsys^{5/3}$.
Two consequences follow. First, the classifier target and the key rate are the same variable up to one system constant: the distribution of $\rzero^{-5/3}$ is the log-SKR distribution. Second, the map is both exponentially nonlinear and thresholded: a positive key requires $\rzero$ above a turn-on value $\rzero^{\mathrm{turn}}$, below which background counts forbid a key. The site-level regime distribution of Sec.~\ref{sec:site_selection} is thus not a modelling convenience but a minimal statistic from which link performance can be assessed,OGS adaptive-optics requirements can be informed, and site conditions can be discretised on a scale uniform with respect to their impact on performance.

\section{Conclusions}
\label{sec:conclusions}

\noindent
The deployment and operation of satellite quantum networks require identifying suitable optical ground-station sites and anticipating favourable atmospheric conditions for communication. Two challenges arise: assessing turbulence at candidate sites without local turbulence measurements, and predicting its evolution sufficiently early to inform station scheduling. We developed and evaluated a data-driven framework addressing both tasks through cross-site estimation of turbulence-regime distributions and intra-night turbulence forecasting. By relating these predictions to optical coupling and a representative quantum-communication performance metric, the framework provides a basis for turbulence-informed site assessment and operational planning.

For site assessment, a gradient-boosted classifier using four surface variables reproduced the local turbulence-regime distributions ranging from $85\%$ to $93\%$ overlap at all four stations, showing that ground-level meteorology carries information on optical turbulence in urban and near-urban environments. When trained exclusively using the ADQOGS dataset and applied without adaptation, the model recovered the regime distributions at Vigo University and Innsbruck University with overlaps of approximately $90\%$, substantially outperforming the reference-site climatology. At Vigo OGS, however, it did not improve upon this benchmark, although the meteorological inputs showed no larger marginal shift. This result indicates that similarity in marginal input distributions alone does not guarantee transferability; site-dependent relationships between surface meteorology and optical turbulence may contribute to the observed performance differences.
As a further illustration of a practical deployment scenario, the model was applied to a station in Waterloo University, using meteorological data alone, without local $\rzero$ measurements. The resulting predictions provide an estimate of the turbulence-regime distribution under observable conditions, although their accuracy could not be independently assessed. This demonstrates the potential applicability of the approach at sites where optical turbulence measurements are not available, while highlighting the need for future measurements to validate its predictions.

For station operation, an LSTM conditioned on the first two hours of the night reduced the forecast MAE by approximately $14\%$ and $10\%$ relative to persistence and climatology at leads up to three hours, and by approximately $21\%$ and $16\%$ over the full six-hour horizon, while providing quantile intervals with near-nominal empirical coverage. A Random Forest classifier predicted whether a night would improve, remain stable, or deteriorate with a macro-$F_1$ of $0.62$, comparable to the direction implied by the LSTM trajectory. Agreement between the two independently trained models identified approximately $77\%$ of nights on which directional accuracy reached $84\%$, yielding a statistically significant confidence signal for scheduling. By providing forecasts of atmospheric turbulence evolution, this approach could complement the cloud-coverage forecasts commonly used by OGS monitoring and control systems, adding an optical-performance metric to station scheduling decisions.

Finally, a simplified analytical model of AO-assisted decoy-state BB84 relates the predicted turbulence conditions to communication performance. Within the stated approximations and away from the background-limited threshold, the logarithm of the pass-averaged secure key rate is linear in $\rzero^{-5/3}$, with a slope determined by the system scale $\Dsys$. Although SKR serves here as a representative operational metric, the relevance of the framework extends beyond QKD. Atmospheric turbulence affects optical coupling in free-space quantum protocols, so the predicted turbulence regimes could also inform their deployment and operation. Quantifying these benefits would require models specific to the relevant scheme and receiver architectures.

These conclusions are subject to the limited number of sites, the use of a single reference station for transfer and forecasting, record lengths of a few months to under two years, and an AO error budget restricted to fitting, aliasing, and temporal terms. Extending training to multiple climatically diverse stations, incorporating larger datasets, and validating predicted key rates against measured satellite passes are natural next steps. Further work should also extend the key-rate analysis to a more comprehensive finite-size security treatment, accounting for the security assumptions and finite-key effects relevant to practical satellite-to-ground QKD implementations. Within these limits, the results indicate that ground-level meteorological measurements, complemented by short in-situ turbulence records, can support both the pre-deployment screening of candidate OGS sites and the night-by-night orchestration of ground-station networks.

%%%%%%%%%%%%%%%%%%%%%%%%%%%%%%%%%%%%%%%%%%%%%%%%%%%%%%%%%%%%%%%
\begin{table*}
\centering
\rotatebox{90}{%
\begin{minipage}{\textheight}
\centering
\renewcommand{\arraystretch}{1.5}
\normalsize
\begin{tabular}{|c|c|c|c|c|c|c|c|}
\thickhline
\textbf{A} & \textbf{B} & \textbf{C} & \textbf{D} & \textbf{E} & \textbf{F} & \textbf{G} & \textbf{H}\\

\hline

~\cite{Wang2014} & 1 & Urban & 4 months & Y & Y & ANN & N 
\\
%\hline

~\cite{Wang2016} & 1 & Astronomical & 7 weeks & Y & Y & ANN & N \\
%\hline

~\cite{jellen2020machine} & 1 & Near-maritime & 15 months & Y & Y & Random Forest & N \\
%\hline

~\cite{jellen2021machine} & 1 & Near-maritime & 7 months & Y & Y & Regression Tree & N \\
%\hline

~\cite{cherubini2022forecasting} & 1 & Astronomical & 11 years & N & N & Unsup. cluster + sup. regressor & N \\
%\hline

~\cite{Lionis2022} & 2 & Near-maritime & 2 - 10 months & Y & Y & ANN & N \\
%\hline

~\cite{saha2022turbulence} & 2 & Urban & 5.45 hours & Y & Y & physics-based CNN & Y \\
%\hline

~\cite{Grose2023} & 1 & Urban & 4 months & N & N (15 Km apart) & RNN & N \\
%\hline

~\cite{jellen2023hybrid} & 1 & Near-maritime & 31 months & Y & Y & physics-based GBDT & N \\
%\hline

~\cite{Lionis2023} & 1 & Near-maritime & 11 months & Y & Y & Random Forest & N \\
%\hline

~\cite{pierzyna2023pi} & 1 & Astronomical & 8 weeks & N & Y & physics-based XGB & N \\
%\hline

~\cite{Celik2024} & 1 & Urban & 2 months & Y & Y & QFNN & N \\
%\hline

~\cite{jellen2024effective} & 2 & Astronomical - Urban & 8 weeks - 3 years & N & Y & RNN & Y \\
%\hline

~\cite{Jaouni2025} & 1 & Urban & 9 months & Y & N (5 Km apart) & RNN & N \\
%\hline

~\cite{pierzyna2025otclim} & 17 & Mixed & 5 years per site & Y & Y & XGB & Y \\
%\hline

~\cite{islam2025free} & 1 & Lab & short duration & Y & Y & XGB & N \\
%\hline

~\cite{medlej2026short} & 1 & Astronomical & 15 years & N & Y & Deep-learning arch. & N \\
%\hline

~\cite{basu2026leveraging} & 1 & Astronomical & 8 weeks & N & Y & Deep-learning arch. & N \\
%\hline

\textbf{This work} & \textbf{4} & \textbf{Urban and near-urban} & \textbf{19-10-8-4 months} & \textbf{Y} & \textbf{Y} & \textbf{XGB \& LSTM + RF} &  \textbf{Y} \\
\thickhline
\end{tabular}%
\caption{\textbf{Representative machine-learning approaches for atmospheric turbulence prediction.} A = Reference; B = Number of sites; C = Type of site; D = Duration of the measured dataset; E = Ground level measurement (Y/N); F = Weather and turbulence measurements co-located (Y/N); G = Algorithm; H = Cross-site (Y/N)}
\label{tab:sota}
\end{minipage}%
}
\end{table*}

\section*{Declarations}
\begin{itemize}
\item \textbf{Availability of data and materials:} The datasets used during the current study are available from the corresponding author upon reasonable request. The code is available at: [\url{https://github.com/GianluDeSantis/Where-to-Place-and-When-to-Operate-an-OGS}].
\item \textbf{Competing interests:} The authors declare that they have no competing interests
\item \textbf{Funding:} 
This research was funded in whole or in part by the Austrian Science Fund (FWF) 10.55776/J4947. We acknowledge support from the Galician Regional Government (consolidation of Research Units: AtlantTIC); the “Hub Nacional de Excelencia en Comunicaciones Cuánticas” funded by the Ministerio para la Transformación Digital y de la Función Pública and the European Union NextGenerationEU; the European Union’s Horizon Europe Framework Programme under the project “Quantum Secure Networks Partnership” (QSNP, grant agreement No 101114043); the European Union under the Project IberianQCI (grant 101249593), the Programa de Cooperación Interreg VI-A España-Portugal (POCTEP) 2021- 2027 through the project QUANTUM IBERIA, and the Horizon Marie Sk{\l}odowska-Curie Fellowship (Project number: 101211639).

\item \textbf{Acknowledgements:} We thank Rodrigo Piera
for valuable initial discussions.

\end{itemize}

% \section*{Acknowledgements:} This research was funded in whole or in part by the Austrian Science Fund (FWF) 10.55776/J4947. We acknowledge support from the Galician Regional Government (consolidation of Research Units: AtlantTIC); the “Hub Nacional de Excelencia en Comunicaciones Cuánticas” funded by the Ministerio para la Transformación Digital y de la Función Pública and the European Union NextGenerationEU; the European Union’s Horizon Europe Framework Programme under the project “Quantum Secure Networks Partnership” (QSNP, grant agreement No 101114043); the European Union under the Project IberianQCI (grant 101249593), and the Programa de Cooperación Interreg VI-A España-Portugal (POCTEP) 2021- 2027 through the project QUANTUM IBERIA.

\clearpage

\bibliographystyle{ieeetr}
\bibliography{references}

% =====================================================================
% SUPPLEMENTARY INFORMATION
% =====================================================================

\clearpage
\onecolumngrid

\begin{center}
    {\LARGE\bfseries Supplementary Material}
\end{center}

\vspace{1cm}

% Reset and customize section numbering
\setcounter{section}{0}
\renewcommand{\thesection}{S\arabic{section}}

% Clear automatic prefix in references to avoid duplication (e.g., S1 S1.1)
\makeatletter
\renewcommand{\p@subsection}{}
\makeatother

\renewcommand{\thesubsection}{\thesection.\arabic{subsection}}

% Reset and customize equation numbering
\setcounter{equation}{0}
\renewcommand{\theequation}{S\arabic{equation}}

\section{From turbulence to secure key rate}
\label{si:theory}

\subsection{Coupling of an uncorrected receiver}
\label{si:theory_uncorrected}

\noindent
Optical turbulence in the atmosphere is caused by refractive index variations in the air, which lead to fluctuations in received power, effective widening of the optical beam, and image distortion \cite{andrews2005laser}. Following Kolmogorov's theory of turbulence, the power spectral density of these refractive-index fluctuations in the inertial subrange is expressed as \cite{kolmogorov1941local}:
\begin{align}
    \Phi_n(\kappa) = 0.033 \, C_n^2 \, \kappa^{-11/3},
\end{align}

where $\kappa$ is the spatial wave number and $C_n^2$ is the refractive index structure parameter, a local measure of turbulence strength. 

As an optical wave propagates through this turbulent medium, it accumulates phase aberrations. The mean squared phase error between two points separated by a distance $r$ on the wavefront is described by the phase structure function, $D_{\Phi}(r)$:
\begin{align}
    D_{\Phi}(r) = \braket{|\Phi(x)-\Phi(x + r)|^2} = 6.88 \left( \frac{r}{r_0}\right)^{5/3}\, ,
\end{align}
where $\braket{\cdot}$ denotes the ensemble average and $r_0$ is the Fried parameter, a path-integrated metric representing the atmospheric coherence length.

Physically, $r_0$ corresponds to the diameter of a circular aperture over which the root-mean-square (rms) wavefront aberration is exactly $1$\,rad, effectively defining the turbulence-limited spatial resolution of the system. For a downlink path from a satellite at altitude $h$, the Fried parameter, assuming a plane-wave model, is defined as:
\begin{align}
    r_0=\Bigg[0.423 \, k^2\sec\left(\xi\right)\int_0^h C_n^2\left(z\right)dz\Bigg]^{-\frac{3}{5}},
\label{eq:fried_param}
\end{align}
where $k=2\pi/\lambda$ is the optical wave number and $\xi$ is the zenith angle (the secant dependence accounts for the increased atmospheric path length at non-zero zenith angles and is commonly used for zenith angles up to approximately $70\degree$).
This quantity serves as the target variable for the algorithms under consideration. Specifically, the quantity defined in Eq.~\ref{eq:fried_param}, obtained from continuous optical measurements at the measurement sites, is used as a figure of merit to quantify the atmospheric turbulence strength to be forecast.

To evaluate the impact of these phase aberrations on an optical receiver of diameter $D$, we consider the phase variance $\sigma^2_\Phi$ across the telescope pupil. Because uniform phase shifts across the entire aperture (the piston mode) do not affect image quality or fiber coupling, Noll \cite{noll1976zernike} analytically calculated the piston-removed phase variance over a circular pupil, obtaining:
\begin{align}
    \sigma^2_{P_0} = 1.03 \left(\frac{D}{r_0}\right)^{5/3}.
\label{eq:si_noll}
\end{align}

This aperture-averaged phase variance directly governs the collection efficiency $\eta$ of a satellite beam into a Single-Mode Fiber (SMF). Based on the Maréchal approximation, the coupling efficiency decays exponentially with the phase variance \cite{ruilier2001coupling}:
\begin{align}
    \eta \approx \eta_0 \, e^{-\sigma^2_{P_0}},
\label{eq:si_marechal}
\end{align}
where $\eta_0 = 0.81$ is the theoretical maximum SMF coupling efficiency for a perfectly flat plane wave, set by the overlap of the unobstructed Airy pattern with the fundamental fibre mode at the matched focal ratio \cite{ruilier2001coupling}. Many QKD implementations employ SMF interfaces, which ensure a well-defined single spatial mode and preserve state indistinguishability, in line with standard single-mode channel assumptions in security models~\cite{pirandola2021satellite}. SMF also facilitates efficient coupling to single-photon detectors (e.g., SNSPDs) and compatibility with deployed fiber infrastructure.
While this exponential form is highly accurate for weak-to-moderate turbulence, it severely underestimates the coupling efficiency in the strong turbulence regime ($D/r_0 \gg 1$). Under these conditions, severe wavefront fragmentation causes the focal spot to break into multiple speckles, resulting in a slower, polynomial decay in coupling efficiency. To accurately model this behavior across all turbulence regimes, the efficiency is conventionally estimated using the extended functional form \cite{andrews2005laser}:
\begin{align}
    \eta \approx \eta_0 \, \frac{1}{1 + \left(\frac{D}{r_0}\right)^{5/3} }.
\label{eq:si_coupling_efficiency}
\end{align}

Equations~\eqref{eq:si_marechal}-\eqref{eq:si_coupling_efficiency} describe the mean coupling of an uncorrected receiver. 
For the machine-learning tasks themselves the simple monotone law of Eq.~\eqref{eq:si_coupling_efficiency} suffices: the Fried parameter (Eq.~\eqref{eq:fried_param}) is the quantity measured and predicted by the algorithms in this work, and Eq.~\eqref{eq:si_coupling_efficiency} provides the coupling-efficiency scale on which the turbulence classes acquire operational meaning, reflecting its impact on system performance.

If we express the coupling loss in decibels as a function of $\rzero$, we have:

\begin{equation}
    L(\rzero) = - 10 \log_{10} \Bigl(\frac{\eta}{\eta_0}\Bigr) = 10 \log_{10} \Bigl[1 + \Bigl(\frac{D}{\rzero}\Bigr)^{5/3}\Bigr] \approx \frac{50}{3} \log_{10} \Bigl(\frac{D}{\rzero}\Bigr).
\end{equation}

Here, the last passage is correct under the hypotheses of $D \gg \rzero$.  
The difference in coupling loss in decibels between subsequent bins is therefore:

\begin{equation}
    \label{eq:delta_loss_decibel}
    \Delta L(\rzero) = \frac{50}{3} \Bigl[  \log_{10} \Bigl(\frac{D}{\rzero'}\Bigr) - \log_{10} \Bigl(\frac{D}{\rzero''}\Bigr) \Big] = \frac{50}{3} \log_{10} \Bigl(\frac{\rzero''}{\rzero'}\Bigr).
\end{equation}

\subsection{Coupling of an AO-corrected receiver}
\label{si:theory_corrected}

\noindent
After \emph{adaptive-optics} (AO) correction, the field at the fibre input is written in Rytov form, $\Psi=\Psi_0\,e^{\chi+i\varphi}$, with residual phase $\varphi$ of variance $\sphi$ and log-amplitude $\chi$ of variance $\sigma^2_\chi$. AO does not act on $\chi$; since scintillation conserves the mean intensity ($\E[e^{2\chi}]=1$), its effect on the mean coupling is of second order, and the mean is set by the residual phase. For an AO system correcting $\nr$ radial Zernike orders at closed-loop frequency $\fAO$, we take~\cite{marulanda2024analysis}
\begin{equation}
    \sphi=\sigma^2_{\mathrm{fit}}+\sigma^2_{\mathrm{alias}}+\sigma^2_{\mathrm{temp}}.
    \label{eq:si_budget}
\end{equation}
The fitting error generalises Eq.~\eqref{eq:si_noll} to $J=(\nr+1)(\nr+2)/2$ corrected modes~\cite{noll1976zernike},
\begin{equation}
    \sigma^2_{\mathrm{fit}}=\Delta_J\left(\frac{D}{\rzero}\right)^{5/3},
\end{equation}
where $\Delta_J$ is Noll's residual coefficient ($\Delta_1=1.03$). The aliasing error is taken as $\sigma^2_{\mathrm{alias}}=0.35\,\sigma^2_{\mathrm{fit}}$~\cite{marulanda2024analysis}. The temporal error, in lumped Greenwood form~\cite{greenwood1977bandwidth,hardy1998adaptive}, is
\begin{equation}
    \sigma^2_{\mathrm{temp}}=28.4\,(\fG\tau)^{5/3},\qquad \fG=0.426\,\frac{\bar v}{\rzero},\qquad \tau=\frac{2}{\fAO},
    \label{eq:si_greenwood}
\end{equation}
with $\bar v$ the turbulence-weighted wind speed, $\fG$ the Greenwood frequency, and $\tau$ the loop delay. This budget reproduces the pseudo-analytic AO model of Ref.~\cite{marulanda2024analysis} to within 20--30\% at its calibration point. Measurement noise, anisoplanatism, and non-common-path errors are neglected.

All three terms scale as $\rzero^{-5/3}$, so the budget reduces to a single system length:
\begin{equation}
    \sphi=\left(\frac{\Dsys}{\rzero}\right)^{5/3},\qquad
    \Dsys\equiv\left[1.35\,\Delta_J\,D^{5/3}+28.4\left(\frac{0.852\,\bar v}{\fAO}\right)^{5/3}\right]^{3/5},
    \label{eq:si_dsys}
\end{equation}
where $1.35$ combines fitting and aliasing, and $0.852\,\bar v/\fAO$ is the wind travel per loop delay. With the Strehl ratio $S=e^{-\sphi}$~\cite{hardy1998adaptive}, the mean coupling is
\begin{equation}
    \etasmf\equiv\E[\eta]=\eta_0\,S=\eta_0\exp\!\left[-\left(\frac{\Dsys}{\rzero}\right)^{5/3}\right],
    \label{eq:si_smf}
\end{equation}
so that $\Dsys$ is the value of $\rzero$ at which $S=1/e$. Without AO, aliasing and temporal errors vanish and $\Delta_J\to\Delta_1$, giving $\Dsys\to1.03\,D$ and recovering Eq.~\eqref{eq:si_marechal}.

\subsection{Link budget and secure key rate}
\label{si:keyrate}

\noindent
Turbulence-independent losses are collected in~\cite{behera2024estimating}
\begin{equation}
    \etastat(\varepsilon)=10^{-L_{\mathrm{static}}/10}\left(\frac{D}{D_{\mathrm{ref}}}\right)^{2}\tau_{\mathrm{zen}}^{\sec\xi(\varepsilon)},\qquad \xi=\frac{\pi}{2}-\varepsilon,
    \label{eq:si_static}
\end{equation}
with elevation $\varepsilon$, $D_{\mathrm{ref}}=\SI{1}{m}$, $L_{\mathrm{static}}$ a representative LEO-downlink zenith loss, and $\tau_{\mathrm{zen}}$ the zenith atmospheric transmittance. This simplified model accounts for atmospheric extinction through a secant airmass approximation but does not explicitly include turbulence-induced beam spreading, beam wandering, scintillation, or pointing losses. Their impact on the power collected by a finite aperture would require a more detailed propagation and power-in-bucket model. Here, we isolate the effect of turbulence on the spatial-mode coupling efficiency through the Fried parameter and the AO correction model developed above. \\
The total transmittance is $\eta=\etastat\,\etasmf\,\etadet$, with $\etadet$ the detection efficiency. The opposite dependences of $\etastat$ ($\propto D^2$) and $\etasmf$ (decreasing in $D$ through $\Dsys$) produce an AO-dependent optimum aperture.
The asymptotic decoy-state BB84 key rate per pulse is~\cite{lo2005decoy}
\begin{equation}
    R=q\left[Q_1\bigl(1-\Htwo(e_1)\bigr)-Q_\mu f_{\mathrm{EC}}\Htwo(E_\mu)\right],\qquad q=\tfrac12,
    \label{eq:si_bb84}
\end{equation}
where $\Htwo$ is the binary entropy, $f_{\mathrm{EC}}$ the error-correction efficiency, and
\begin{equation}
\begin{aligned}
    Q_\mu&=1-e^{-\mu\eta}+Y_0, & E_\mu&=\frac{e_d\,(1-e^{-\mu\eta})+\tfrac12Y_0}{Q_\mu},\\
    Q_1&=\mu e^{-\mu}Y_1,\quad Y_1=Y_0+\eta(1-Y_0), & e_1&=\frac{\tfrac12Y_0+e_d\,\eta}{Y_1},
\end{aligned}
\end{equation}
with $\mu$ the mean signal photon number, $Y_0$ the background yield, and $e_d$ the intrinsic error probability. The secure key rate is $\mathrm{SKR}=\Rrep R(\eta)$, with $\Rrep$ the repetition rate, and its pass average is $\overline{\mathrm{SKR}}=\Rrep\,\E[R(\eta)]$. For $Y_0\ll\mu\eta\ll1$, $Q_\mu\simeq\mu\eta$, $Q_1\simeq\mu e^{-\mu}\eta$, and $E_\mu\simeq e_1\simeq e_d$, so that
\begin{equation}
    R\simeq q\,\mu\,C\,\eta,\qquad C\equiv e^{-\mu}\bigl(1-\Htwo(e_d)\bigr)-f_{\mathrm{EC}}\Htwo(e_d).
    \label{eq:si_linear}
\end{equation}
Because $R$ is linear in $\eta$, the pass-averaged rate depends on the coupling statistics only through $\E[\eta]$. Combining Eqs.~\eqref{eq:si_smf} and~\eqref{eq:si_linear},
\begin{equation}
    \ln\overline{\mathrm{SKR}}=\ln\!\left(\Rrep\,q\,\mu\,C\,\etastat\,\eta_0\,\etadet\right)-\left(\frac{\Dsys}{\rzero}\right)^{5/3},
    \label{eq:si_arrhenius}
\end{equation}
which is Eq.~\eqref{eq:arrhenius} of the main text.

\subsection{Key-generation threshold}
\label{si:theory_keyrate}

\noindent
For one-way post-processing, a positive key requires $E_\mu<E_{\mathrm{thr}}\approx0.11$. Near threshold the error rate is background-dominated, and setting $E_\mu=E_{\mathrm{thr}}$ gives the minimum transmittance
\begin{equation}
    \eta_{\min}=\frac{1/2-E_{\mathrm{thr}}}{E_{\mathrm{thr}}-e_d}\,\frac{Y_0}{\mu}.
\end{equation}
Since Eq.~\eqref{eq:si_smf} carries the entire $\rzero$ dependence, the key rate becomes positive above the turn-on Fried parameter
\begin{equation}
    \rzero^{\mathrm{turn}}=\frac{\Dsys}{\bigl(\sigma^2_{\max}\bigr)^{3/5}},\qquad
    \sigma^2_{\max}=\ln\frac{\eta_0\,\etastat\,\etadet}{\eta_{\min}}.
    \label{eq:si_turnon}
\end{equation}
$\rzero^{\mathrm{turn}}$ is a system parameter. It exists only because $Y_0>0$, since a pure-loss channel has positive secret-key capacity at any transmittance~\cite{pirandola2017fundamental}, and it therefore marks a signal-to-background crossing rather than a loss limit. It scales with $\Dsys$ and, for $\nr\to\infty$, saturates at the loop-rate floor $28.4^{3/5}(0.852\,\bar v/\fAO)(\sigma^2_{\max})^{-3/5}$.

Equations~\eqref{eq:si_arrhenius} and~\eqref{eq:si_turnon} motivate the use of the regime distribution, rather than the mean Fried parameter, as the learning target of Sec.~\ref{sec:site_selection} of the main text. The map $\rzero\mapsto\overline{\mathrm{SKR}}$ is exponential and thresholded. Hence $\langle\mathrm{SKR}(\rzero)\rangle\neq\mathrm{SKR}(\langle\rzero\rangle)$ by Jensen's inequality, and link availability is determined by the probability mass below $\rzero^{\mathrm{turn}}$, which the mean does not convey.

\subsection{Validity of the model}
\label{si:validity}

\noindent
The model rests on two weak-perturbation assumptions. The Strehl approximation requires $\sphi\lesssim1$--$2~\mathrm{rad}^2$, and the log-normal amplitude model requires $\sigma^2_\chi<0.3$, equivalently a Rytov variance $\sigma^2_R\lesssim1$ (for a plane wave over a homogeneous path, $\sigma^2_R=1.23\,C_n^2k^{7/6}z^{11/6}$)~\cite{andrews2005laser}. Both fail at low elevation. In that regime the aperture term should be replaced by the long-term-beam transmissivity~\cite{ghalaii2022quantum}
\begin{equation}
    \eta_{\mathrm{lt}}=1-\exp\!\left(-\frac{2a_R^2}{w_{\mathrm{lt}}^2}\right),\qquad
    w_{\mathrm{lt}}=w_z\sqrt{1+1.63\,(\sigma^2_R)^{6/5}\Lambda},
\end{equation}
with $a_R=D/2$, $w_z$ the diffraction-limited beam radius at the receiver, and $\Lambda$ the receiver Fresnel ratio. Finite-key effects, whose penalties scale as $N^{-1/2}$ and are largest near turn-on~\cite{lim2014concise}, and coupling fluctuations, which require second-moment statistics, are outside the present scope.

% =====================================================================
\section{Site assessment}
\label{si:site}
% =====================================================================

\subsection{Data and features}
\label{si:preprocessing}

\noindent
Measurements from ADQOGS, Vigo University, Vigo OGS, and Innsbruck University were harmonised into a common schema, and timestamps were converted from UTC to local standard time before feature generation. The Fried parameter was measured at \SI{500}{nm} with a c-DIMM~\cite{jabet2021c}. Non-numeric entries were treated as missing; rows with a missing target or predictor were discarded without imputation or interpolation; and samples outside the reliable instrument range $\rzero\in[0.5,30]$~cm were excluded. The retained records span 19 (Abu Dhabi), 4 (Vigo University), 8 (Vigo OGS), and 10 (Innsbruck University) months.

The predictors are temperature $T$, pressure $P$, relative humidity $H$, and precipitable water column (PWC), augmented by the cyclic encodings of the main text (Sec.~\ref{sec:site_selection}). The day-of-year phase uses a fixed year length of 365.25 days, and the time-of-day phase has minute resolution. The feature vectors are
\begin{align}
    \mathbf{x}_{\mathrm{single}}&=\{T,P,H,\mathrm{PWC},\mathrm{month},\sin\theta_{\mathrm{doy}},\cos\theta_{\mathrm{doy}},\sin\theta_{\mathrm{tod}},\cos\theta_{\mathrm{tod}}\},\\
    \mathbf{x}_{\mathrm{cross}}&=\{T,P,H,\mathrm{PWC},\sin\theta_{\mathrm{tod}},\cos\theta_{\mathrm{tod}}\}.
\end{align}
Seasonal features are excluded from $\mathbf{x}_{\mathrm{cross}}$ because the stations operated over different and only partially overlapping periods, so that seasonal encodings could identify site-specific sampling schedules rather than transferable meteorological relationships.

\begin{figure*}[htbp]
    \centering
    \includegraphics[width=\linewidth]{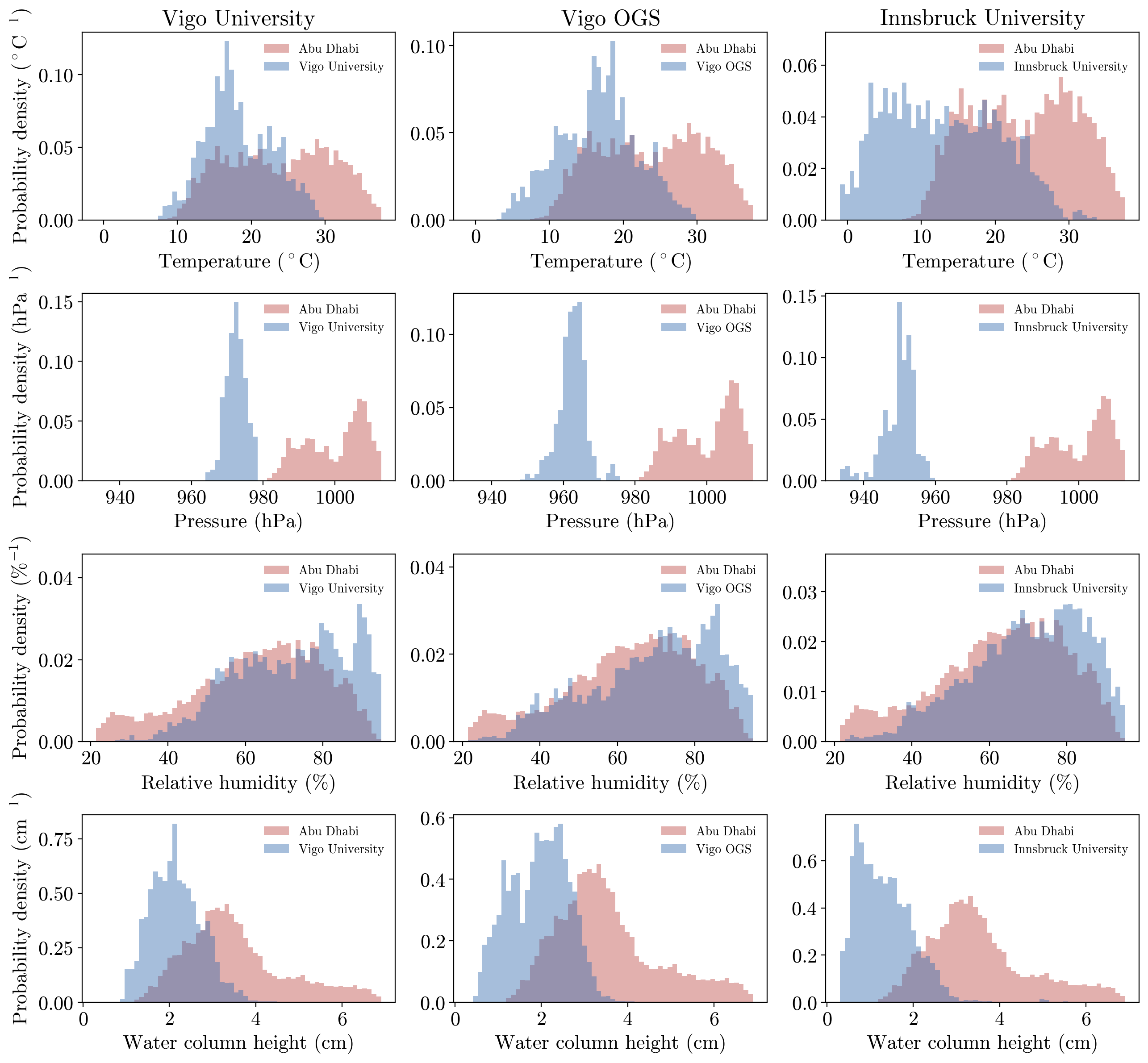}
    \caption{Distributions of the meteorological predictors at the three target sites (columns: Vigo University, Vigo OGS, Innsbruck University; blue) compared with ADQOGS (red). Rows show temperature $T$, pressure $P$, relative humidity $H$, and precipitable water column (PWC). Histograms are normalised to unit area, so the vertical axis is a probability density; bins are shared within each row and span the 0.5th--99.5th percentile range of the four sites combined.}
    \label{fig:si_input_distributions}
\end{figure*}

Figure~\ref{fig:si_input_distributions} compares the distributions of the four meteorological predictors at each target site with those at Abu Dhabi site, the training site of the cross-site experiments. It thereby shows the extent of the covariate shift the model must bridge when transferred to each target site.

\subsection{Exploratory dependence analysis}
\label{si:exploratory}

\noindent
The correlation matrices and feature importances of Fig.~\ref{fig:motivation} (main text) use the four meteorological predictors only. Importance was estimated with a random forest regressor of continuous $\rzero$ (150 trees, maximum depth 12, minimum 20 samples per leaf) fitted on $80\%$ of the observing nights (night-grouped split), as the mean decrease in $R^2$ on this training partition over five permutations of each predictor. Negative values are set to zero, error bars denote the standard deviation over permutations, and datasets exceeding 25{,}000 samples were randomly subsampled to that size. This regressor serves only for exploration and is distinct from the classifier of Sec.~\ref{si:classifier}.

\subsection{Classifier}
\label{si:classifier}

\noindent
Regimes are classified with XGBoost~\cite{chen2016xgboost} (objective \texttt{multi:softprob}). Hyperparameters (Table~\ref{tab:si_xgb}) were selected by cross-validation on the Abu Dhabi reference site and held fixed in all experiments. Median imputation, fitted on training data only, is retained as a safeguard. Class imbalance is handled by inverse-frequency sample weights,
\begin{equation}
    w_k=\frac{N}{K'N_k},
\end{equation}
where $N$ is the number of training samples, $N_k$ the number in class $k$, and $K'\leq5$ the number of classes present in the training partition. Weights are recomputed for each split, and no synthetic oversampling is used.

\begin{table}[htbp]
\centering
\caption{XGBoost hyperparameters, selected on the Abu Dhabi reference site and fixed across experiments.}
\label{tab:si_xgb}
\begin{tabular}{llll}
\hline
Parameter & Value & Parameter & Value \\
\hline
\hline
\texttt{n\_estimators}     & 747    & \texttt{min\_child\_weight} & 7 \\
\texttt{max\_depth}        & 6      & \texttt{gamma}              & 0.2499 \\
\texttt{learning\_rate}    & 0.2434 & \texttt{reg\_alpha}         & 0.0150 \\
\texttt{subsample}         & 0.7089 & \texttt{reg\_lambda}        & 6.9455 \\
\texttt{colsample\_bytree} & 0.6874 & \texttt{objective}          & \texttt{multi:softprob} \\
\hline
\end{tabular}
\end{table}

\subsection{Data partitioning and probability calibration}
\label{si:splitting}

\noindent
All partitions are grouped by observing night, with samples recorded before local noon assigned to the preceding night. A sample-level random split yielded substantially higher apparent performance, consistent with temporal leakage between autocorrelated samples.

Probabilities are calibrated by temperature scaling~\cite{guo2017calibration},
\begin{equation}
    P^{(T)}(y=k\mid\mathbf{x})=\frac{\exp\bigl(z_k(\mathbf{x})/T\bigr)}{\sum_{j=0}^{K-1}\exp\bigl(z_j(\mathbf{x})/T\bigr)},
\end{equation}
where $z_k$ are the classifier logits and $T$ minimises the negative log-likelihood over $T\in\{0.50,0.55,\ldots,5.00\}$ on a calibration fold disjoint from both the fitting and the evaluation data. The predicted site distribution is the mean calibrated probability,
\begin{equation}
    \hat p_k=\frac{1}{N}\sum_{i=1}^{N}P^{(T)}(y=k\mid\mathbf{x}_i),
\end{equation}
which retains per-sample uncertainty rather than counting arg-max assignments.

\paragraph{Single-site setting.} An outer 80/20 night-grouped split defines training and test data. The training data are further split by night into an inner fitting fold and a calibration fold. The classifier and its temperature are then frozen and evaluated on the test data.

\paragraph{Cross-site setting.} The deployed classifier is trained on the complete Abu Dhabi dataset. Its temperature is obtained from a separate night-grouped 80/20 split of the Abu Dhabi data (fit on 80\%, calibrate on 20\%) and applied unchanged to all target sites, which are excluded from model development and calibration.

\paragraph{Repetitions.} The pipeline is repeated with four random seeds, each redrawing the outer, inner, and cross-site calibration splits, and hence the temperatures. Reported uncertainties are standard deviations over these repetitions; they quantify pipeline stochasticity, not variability across measurement campaigns.

\subsection{Evaluation metrics}
\label{si:metrics_site_selection}

\noindent
\paragraph{Wasserstein distance.} In addition to the overlap defined in the main text, the ordering of the classes is accounted for by the first Wasserstein distance~\cite{rubner2000earthmover},
\begin{equation}
    W_1(\hat{\mathbf p},\mathbf p)=\sum_{k=0}^{K-2}\bigl|\hat F_k-F_k\bigr|\,(\rho_{k+1}-\rho_k),\qquad F_k=\sum_{j\leq k}p_j,\quad \hat F_k=\sum_{j\leq k}\hat p_j,
\end{equation}
with representative locations $\boldsymbol\rho=(1.5,\,4.5,\,9,\,18,\,30)$~cm. The first four are the midpoints of the finite classes. The value of the open-ended class $[24,\infty)$ is a modelling choice on which $W_1$ depends, and the same $\boldsymbol\rho$ is used for the model and the benchmark.

\paragraph{Climatological benchmark.} The empirical class distribution of Abu Dhabi is used as a fixed prediction for every target site. The resulting overlap and $W_1$ form the baseline for the cross-site model.

\paragraph{Per-sample metrics.} Using arg-max predictions $\hat y_i$, we report accuracy, macro-$F_1$ (unweighted mean of per-class $F_1$), and weighted-$F_1$ (per-class $F_1$ weighted by the true class support), where per-class $F_1$ is the harmonic mean of precision and recall (Table~\ref{tab:si_persample_metrics_site_selection}). These metrics are secondary, since the objective is the site distribution rather than the classification of individual samples. Temperature scaling does not alter the arg-max. The cross-site classifier is trained on the full Abu Dhabi dataset and evaluated on the full target data, so its hard predictions are identical across seeds and their standard deviation is zero.

\begin{table}[htbp]
\centering
\caption{Per-sample classification metrics (mean $\pm$ standard deviation over four seeds). Cross-site values have zero seed-to-seed variance by construction: the cross-site model is trained on the full ADQOGS dataset and evaluated on the entire target site, so the only seed-dependent quantity is the calibration temperature, which rescales probabilities without changing the predicted class.}
\label{tab:si_persample_metrics_site_selection}
\begin{tabular}{llccc}
\hline
Setting & Site & Accuracy & Macro-$F_1$ & Weighted-$F_1$ \\
\hline
\hline
Single-site & ADQOGS   & $0.63 \pm 0.02$ & $0.37 \pm 0.01$ & $0.62 \pm 0.02$ \\
            & Vigo University & $0.58 \pm 0.03$ & $0.37 \pm 0.01$ & $0.56 \pm 0.03$ \\
            & Vigo OGS        & $0.59 \pm 0.03$ & $0.35 \pm 0.04$ & $0.58 \pm 0.03$ \\
            & Innsbruck University       & $0.61 \pm 0.02$ & $0.38 \pm 0.02$ & $0.61 \pm 0.02$ \\
\hline
Cross-site  & Vigo University & $0.55$ & $0.25$ & $0.51$ \\
            & Vigo OGS        & $0.48$ & $0.25$ & $0.45$ \\
            & Innsbruck University     & $0.43$ & $0.21$ & $0.40$ \\
\hline
\end{tabular}
\end{table}

\subsection{Discarded feature variants}
\label{si:variants}

\noindent
Derived predictors were tested as additions to the base set: dew-point depression, vapour-pressure quantities, pairwise interactions, and calendar year. Each variant was evaluated with the same pipeline and ranked by the mean cross-site overlap over the three target sites. None yielded a consistent improvement.

\section{Intra-night forecasting}
\label{si:intranight}
% =====================================================================
 
This section details the forecasting system of Sec.~\ref{sec:intranight} of the main text. All hyperparameters are fixed across folds and seeds.
 
\subsection{Data preparation}
\label{si:orch-data}

\paragraph{Observing nights.} One-minute measurements from Abu Dhabi (25 June 2024 to 31 March 2026, without October 2024 and August 2025) were converted to local standard time and assigned to the night beginning at the preceding local noon. Night-time samples are those with illuminance below \SI{10}{lux}. Instrument dropouts, in which the c-DIMM reports near-zero $\rzero$ throughout a night, are removed by retaining only nights whose median $\tilde r_0\in[0.5,30]$~cm.
 
\paragraph{Gridding and windowing.} Night-time samples with $\rzero\in[0.5,30]$~cm are averaged onto a uniform grid of step $\Delta=\SI{10}{\minute}$ and trimmed to the first and last finite entries. A window anchored at step $i$ comprises the history $\mathbf h_i=(r_0[i-n_H+1],\ldots,r_0[i])$, with $n_H=12$ steps (\SI{2}{\hour}), and the targets $r_0[i+\tau]$, $\tau=1,\ldots,n_F$, with $n_F=36$ steps (\SI{6}{\hour}). Missing targets are handled by the validity mask $m_{i,\tau}=\mathbf 1[r_0[i+\tau]\ \text{finite}]$. A window is retained if its history is gap-free and $\sum_\tau m_{i,\tau}\geq12$; masked steps are excluded from losses and metrics, so that nights shorter than the horizon contribute at their available leads.
 
\subsection{Walk-forward protocol}
\label{si:orch-protocol}

\noindent 
Each night is assigned wholly to a single partition. Each task is evaluated on its own eligible nights: the quantitative model on the 373 nights that yield at least one valid forecast window, and the directional model on the 278 nights with a valid directional record (Sec.~\ref{si:orch-rf}). The union of these 396 nights is sorted chronologically. The first 40\% form the initial training block, and the remaining 60\% are divided into four equal chronological test blocks, so that both tasks share the same calendar boundaries in every fold and no test night of either task precedes a training night of the other. Fold $k$ trains on all nights preceding its test block (expanding window). The most recent $\max(5,\,15\%)$ LSTM nights of each training block form a validation set for early stopping and band calibration (Table~\ref{tab:si_folds}). The trajectory-implied direction and the agreement gate (Sec.~\ref{si:orch-agreement}) require both models and are evaluated on the 146 test nights covered by both. The final test block (November 2025 to February 2026) contains only 13 directional test nights, as few winter nights satisfy the directional eligibility criteria, and therefore contributes little to the pooled directional scores.
 
Input standardisation and the feature climatology (Sec.~\ref{si:orch-lstm}) are estimated on the model-fitting nights only, i.e.\ the training block without its validation nights. The climatology baseline (Sec.~\ref{si:orch-baselines}) uses the full training block. Test nights never enter any fitted quantity. Because windows within a night are autocorrelated, fold-to-fold variability is used as the robustness measure rather than treating windows as independent samples.
 
\begin{table}[htbp]
\centering
\caption{Walk-forward folds. Folds are cut on the chronologically sorted union of LSTM and Random Forest (RF) nights; each model uses its own eligible nights within each block. Test windows are the rolling quantitative windows evaluated in each fold. The four test blocks contain 161 RF test nights, of which 146 are also covered by the LSTM.}
\label{tab:si_folds}
\begin{tabular}{lccccc}
\hline
Fold & LSTM train / val. nights & LSTM test nights & Test windows & RF train nights & RF test nights \\
\hline
\hline
1 & 128 / 22 & 58 & 1662 & 117 & 49 \\
2 & 177 / 31 & 57 & 1092 & 166 & 49 \\
3 & 226 / 39 & 48 & 415  & 215 & 50 \\
4 & 267 / 46 & 60 & 452  & 265 & 13 \\
\hline
\end{tabular}
\end{table}
 
\subsection{Quantitative model}
\label{si:orch-lstm}
 
\paragraph{Target.} The network predicts increments relative to the anchor, $\delta_{i,\tau}=r_0[i+\tau]-r_0[i]$, and the trajectory is reconstructed as $\hat r_0[i+\tau]=r_0[i]+\hat\delta_{i,\tau}$.
 
\paragraph{Inputs.} Each history step carries five standardised features: the gridded $\rzero$; the previous night's median $\rzero$; two climatological summaries; and the time elapsed since the first night-time sample, a proxy for time since sunset. Let $\bar\delta_{\beta,\tau}$ denote the mean increment at lead $\tau$ over training nights whose day of year lies in the 30-day bucket $\beta$, falling back to the global mean increment at that lead for empty buckets. The two summaries are the horizon-mean increment $n_F^{-1}\sum_\tau\bar\delta_{\beta,\tau}$ and the terminal increment $\bar\delta_{\beta,n_F}$. The previous-night median is taken from the preceding night if it lies within five days, and otherwise from the expanding median over all prior nights. For the first night, which always belongs to the initial training block, its own median is used. Concurrent meteorological variables were excluded, as they gave no measurable improvement once the turbulence history was included.
 
\paragraph{Architecture and loss.} A bidirectional LSTM encoder (96 units) is followed by an LSTM decoder (32 units). The final encoder state is repeated $n_F$ times and fed to the decoder, and a time-distributed affine layer outputs $(c,a,b)$ at each lead. The quantiles
\begin{equation}
    \hat\delta^{(0.1)}=c-\operatorname{softplus}(a),\qquad \hat\delta^{(0.5)}=c,\qquad \hat\delta^{(0.9)}=c+\operatorname{softplus}(b)
\end{equation}
are monotone by construction, which prevents quantile crossing. Training minimises the masked pinball loss
\begin{equation}
    \mathcal L=\frac{\sum_i\sum_{\tau}\sum_{q\in\mathcal Q}m_{i,\tau}\,\rho_q\bigl(\delta_{i,\tau}-\hat\delta^{(q)}_{i,\tau}\bigr)}{|\mathcal Q|\sum_i\sum_\tau m_{i,\tau}},\qquad \rho_q(e)=\max\{qe,(q-1)e\},
\end{equation}
with $\mathcal Q=\{0.1,0.5,0.9\}$; target increments at masked steps are set to zero and do not contribute. The median is the point forecast, and the outer quantiles define the predictive band (Sec.~\ref{si:orch-band}). The training configuration is listed in Table~\ref{tab:si_lstm}.
 
\paragraph{Seeds.} Each fold is trained with four seeds (TensorFlow, NumPy, and Python generators fixed). Multithreaded TensorFlow kernels are not bit-wise deterministic, so repeated runs differ marginally (below \SI{0.01}{\centi\metre} in lead-averaged MAE); directions derived from the trajectory (Sec.~\ref{si:orch-agreement}) can change on nights whose predicted median lies close to a regime edge. Per-seed quantile trajectories are averaged step-wise before scoring, so the reported metrics are those of the seed-averaged forecast, not averages of per-seed metrics.
 
\paragraph{Rejected alternatives.} A lead-dependent convex blend with the seasonal climatology, model fusion, and post-hoc bias correction were also evaluated. None provided a reliable improvement over the LSTM alone.
 
\begin{table}[htbp]
\centering
\caption{Quantile-LSTM configuration, fixed across folds and seeds.}
\label{tab:si_lstm}
\begin{tabular}{ll}
\hline
Component & Value \\
\hline
\hline
Encoder / decoder & Bidirectional LSTM, 96 units / LSTM, 32 units \\
Output head & Time-distributed Dense(3), monotone quantiles $\{0.1,0.5,0.9\}$ \\
Dropout / recurrent dropout & 0.2 / 0.1 (both layers) \\
Optimiser & Adam, learning rate $3\times10^{-3}$, batch size 128 \\
Epochs & $\leq200$; early stopping on validation loss (patience 20, best weights) \\
Learning-rate schedule & Halved after 7 stagnant epochs, minimum $10^{-5}$ \\
History / horizon & 12 / 36 steps (\SI{2}{\hour} / \SI{6}{\hour}) \\
Seeds & 4 \\
\hline
\end{tabular}
\end{table}
 
\subsection{Predictive-band calibration}
\label{si:orch-band}

\noindent 
The raw 10--90\% intervals are too narrow after quantile training. For each lead, a width factor $\alpha_\tau\geq1$ scales the band about the median,
\begin{equation}
    \Bigl[\hat\delta^{(0.5)}-\alpha_\tau\bigl(\hat\delta^{(0.5)}-\hat\delta^{(0.1)}\bigr),\;
    \hat\delta^{(0.5)}+\alpha_\tau\bigl(\hat\delta^{(0.9)}-\hat\delta^{(0.5)}\bigr)\Bigr],
\end{equation}
with $\alpha_\tau$ selected from 21 values in $[1,3]$ to minimise $|\text{coverage}-0.80|$ on the validation nights. If fewer than ten valid validation pairs are available at a lead, $\alpha_\tau=1$. The factor is then frozen for testing. Only the central coverage is calibrated: the lower bound has nominal one-sided coverage of 0.90, and the value of $\approx0.90$ reported in the main text is the empirical test-set fraction of observations above it.
 
\subsection{Reference baselines}
\label{si:orch-baselines}

\noindent
Persistence predicts $\hat r_0(t+\tau)=r_0(t)$. Climatology predicts $\hat r_0(t+\tau)=r_0(t)+\bar\delta_{\beta,\tau}$, with $\bar\delta_{\beta,\tau}$ as in Sec.~\ref{si:orch-lstm} but estimated on the full training block (Sec.~\ref{si:orch-protocol}).
 
\subsection{Directional model}
\label{si:orch-rf}

\paragraph{Labels.} With the regime index $c(r)=\sum_{e}\mathbf 1[r\geq e]$ over the four regime edges $\{3, 6,12, 24\}$~cm, let $c_{\mathrm{hist}}=c\bigl(\operatorname{median}\mathbf h\bigr)$ for the first 12 steps of the night, and $c_{\mathrm{rest}}$ the regime of the median over all subsequent valid night-time samples. Both medians are computed from the same filtered night-time samples ($\rzero\in[0.5,30]$~cm) as the LSTM grid (Sec.~\ref{si:orch-data}), so that instrument dropouts do not enter the labels. The label
\begin{equation}
    y=\operatorname{sign}\bigl(c_{\mathrm{rest}}-c_{\mathrm{hist}}\bigr)+1\in\{0,1,2\}
\end{equation}
corresponds to \textsc{degrade}, \textsc{stable}, and \textsc{improve}. A night is eligible if it spans at least 18 grid steps and its history contains no gap exceeding \SI{20}{\minute}; 278 nights qualify, of which 53 are \textsc{degrade}, 209 \textsc{stable}, and 16 \textsc{improve}.
 
\paragraph{Features and model.} Four night-level features are used: the previous night's median $\rzero$, the history median $\rzero$, and the ordinary least-squares slopes (per hour) of surface temperature and relative humidity over the three hours before night onset. Each slope requires at least three valid samples. Missing slopes are filled with the expanding median over preceding nights, or with zero if no prior value exists. The classifier is a random forest with 400 trees, balanced class weights, random state 42, and scikit-learn (version 1.9) defaults otherwise. It is fitted once per fold and is not seed-averaged. A nested hyperparameter search (128 configurations of tree count, depth, minimum leaf size, feature subsampling, and class weighting, selected within each training block by repeated stratified cross-validation) gave a pooled test macro-$F_1$ of 0.64 against 0.63 for the default configuration, with identical degradation recall; the default configuration was therefore retained.
 
\subsection{Agreement gate}
\label{si:orch-agreement}

\noindent 
The two models are trained and evaluated independently and are not fused. The gate is evaluated on the 146 test nights covered by both models. The LSTM forecast is converted to a direction as
\begin{equation}
    \hat y_{\mathrm{traj}}=\operatorname{sign}\Bigl[c\Bigl(\operatorname{median}_{\tau=1,\ldots,36}\hat r_0[i+\tau]\Bigr)-c_{\mathrm{hist}}\Bigr]+1,
\end{equation}
using the first eligible window of the night, and the night is flagged as in agreement if $\hat y_{\mathrm{traj}}=\hat y_{\mathrm{RF}}$. The LSTM median always spans the full six-hour horizon, whereas the true and random-forest directions refer to the observed remainder of the night. The two coincide for remainders of up to six hours. One decision is made per night, while quantitative metrics use all eligible windows.
 
The informativeness of the flag is the difference in random-forest directional accuracy between agreement and disagreement nights. Its significance is assessed with 1{,}000 permutations of the agreement labels across nights, preserving the number of agreement nights and each night's correctness. The one-sided $p$-value is the fraction of permuted gaps greater than or equal to the observed one; with a fixed generator seed, $p<0.001$ denotes that no permutation reached the observed gap.
 
\subsection{Evaluation metrics}
\label{si:orch-metrics}
 
\paragraph{Quantitative.} At each lead, over valid masked steps, we compute the mean absolute error $\mathrm{MAE}_\tau=\operatorname{mean}_i|r_0[i+\tau]-\hat r_0[i+\tau]|$, the median relative error $\operatorname{median}_i|r_0-\hat r_0|/\max(r_0,\,0.5~\mathrm{cm})$, and the Spearman correlation $\rho_\tau$; leads with fewer than ten valid pairs are omitted. Per-fold metrics are combined using test-window weights. Headline values in the main text aggregate leads up to \SI{3}{\hour}. Band quality is quantified by the empirical central coverage, the fraction of observations below the lower bound, and the mean interval width.
 
\paragraph{Directional.} Macro-$F_1$, accuracy, and per-class recall are computed on the pooled out-of-fold predictions of the four test blocks rather than averaged across folds, since macro-$F_1$ is nonlinear. The comparison between the Random Forest, the trajectory-implied direction, and the baseline (main-text Tab.~\ref{tab:orch_dir}) uses the 146 nights covered by both models; the Random Forest alone is also reported on all 161 of its test nights (Sec.~\ref{si:orch-results}). The baseline is a majority-class (always-\textsc{stable}) predictor. Degradation recall is emphasised because a missed deterioration is operationally the costliest error.
 
\subsection{Supplementary results}
\label{si:orch-results}

\noindent 
Tables~\ref{tab:si_quant_lead} and~\ref{tab:si_band_lead} report quantitative and predictive-band performance by lead. Table~\ref{tab:si_confusion} gives the Random Forest confusion matrix on all 161 of its test nights: recalls are 0.45 (\textsc{degrade}, 15/33), 0.83 (\textsc{stable}, 98/118), and 0.70 (\textsc{improve}, 7/10), with an overall accuracy of $120/161=0.75$ and a macro-$F_1$ of 0.63. The \textsc{improve} recall rests on ten nights and is correspondingly uncertain.
 
\begin{table}[htbp]
\centering
\caption{Per-lead quantitative performance on test data, combined over folds with test-window weights. Entries: persistence / climatology / LSTM.}
\label{tab:si_quant_lead}
\begin{tabular}{lccc}
\hline
Lead & MAE (cm) & Median relative error & Spearman $\rho$ \\
\hline
\hline
\SI{1}{\hour} & 1.46 / 1.43 / 1.33 & 0.16 / 0.16 / 0.15 & 0.59 / 0.60 / 0.61 \\
\SI{2}{\hour} & 1.92 / 1.80 / 1.58 & 0.23 / 0.22 / 0.20 & 0.50 / 0.52 / 0.54 \\
\SI{3}{\hour} & 2.08 / 1.95 / 1.69 & 0.26 / 0.24 / 0.22 & 0.40 / 0.41 / 0.43 \\
\SI{4}{\hour} & 2.16 / 2.05 / 1.67 & 0.28 / 0.26 / 0.22 & 0.36 / 0.33 / 0.36 \\
\SI{5}{\hour} & 2.32 / 2.15 / 1.63 & 0.34 / 0.29 / 0.22 & 0.33 / 0.31 / 0.33 \\
\SI{6}{\hour} & 2.46 / 2.16 / 1.73 & 0.36 / 0.29 / 0.23 & 0.44 / 0.37 / 0.34 \\
\hline
\end{tabular}
\end{table}
 
\begin{table}[htbp]
\centering
\caption{Per-lead quality of the calibrated predictive band on test data (nominal central coverage 0.80).}
\label{tab:si_band_lead}
\begin{tabular}{lccc}
\hline
Lead & Coverage & Fraction below lower bound & Width (cm) \\
\hline
\hline
\SI{1}{\hour} & 0.844 & 0.075 & 4.76 \\
\SI{2}{\hour} & 0.811 & 0.089 & 5.27 \\
\SI{3}{\hour} & 0.792 & 0.101 & 5.21 \\
\SI{4}{\hour} & 0.804 & 0.114 & 5.31 \\
\SI{5}{\hour} & 0.812 & 0.128 & 5.50 \\
\SI{6}{\hour} & 0.788 & 0.144 & 5.55 \\
\hline
\end{tabular}
\end{table}
 
\begin{table}[htbp]
\centering
\caption{Random-forest directional confusion matrix on the 161 pooled out-of-fold test nights (rows: true class; columns: predicted class).}
\label{tab:si_confusion}
\begin{tabular}{lcccc}
\hline
True $\backslash$ predicted & \textsc{degrade} & \textsc{stable} & \textsc{improve} & Total \\
\hline
\hline
\textsc{degrade} & 15 & 18 & 0  & 33  \\
\textsc{stable}  & 12 & 98 & 8  & 118 \\
\textsc{improve} & 0  & 3  & 7  & 10  \\
\hline
Total            & 27 & 119 & 15 & 161 \\
\hline
\end{tabular}
\end{table}

\end{document}